\documentclass[sigconf,natbib=true]{acmart}
\usepackage[english]{babel}
\usepackage{booktabs}
\usepackage{siunitx}
\usepackage{textgreek}
\usepackage[inkscape=false]{svg}
\usepackage[table]{xcolor}
\usepackage{multirow}
\usepackage{geometry}
\usepackage{framed}
\usepackage{caption}
\usepackage{graphicx}
\usepackage{tabularx}

\definecolor{lightgray}{gray}{0.92}

\AtBeginDocument{%
  }

\copyrightyear{2027}
\acmYear{2027}
\setcopyright{cc}
\setcctype{by-nc-nd}
\acmConference[CHIIR '27]{Proceedings of the 2027 ACM SIGIR Conference on Human Information Interaction and Retrieval}{2027}{Berlin, Germany}
\acmBooktitle{Proceedings of the 2027 ACM SIGIR Conference on Human Information Interaction and Retrieval (CHIIR '27), Berlin, Germany}

\usepackage{xspace}

\usepackage{xcolor}
\definecolor{dgrey}{gray}{0.2}

\usepackage{subcaption}

\usepackage{cleveref} 
\usepackage[inline]{enumitem} 
\usepackage{multirow}
\usepackage{listings}
\usepackage{tcolorbox}

\newcommand{\myparagraph}[1]{\paragraph*{\hspace*{-\parindent}\normalsize\bf#1}}

\usepackage{balance} 
\begin{document}


\title[Zero-Click News]{Zero-Click News: \\How Evolving Search Interfaces Shape News Seeking}


\author{Alisa Rieger}
\email{alisa.rieger@gesis.org}
\orcid{0000-0002-2274-1606}
\affiliation{%
  \institution{GESIS - Leibniz Institute for the Social Sciences}
  \city{Cologne}
  \country{Germany}
}

\author{Ardelia Christina}
\email{ardelia.christina@gesis.org}
\orcid{0009-0002-0020-0013}
\affiliation{%
  \institution{GESIS - Leibniz Institute for the Social Sciences}
  \city{Cologne}
  \country{Germany}
}

\author{Vitalii Hirak}
\email{vitalii.hirak@hhu.de}
\orcid{0009-0008-8456-5629}
\affiliation{%
  \institution{Heinrich Heine Universität Düsseldorf}
  \city{Düsseldorf}
  \country{Germany}
}

\author{Stefan Dietze}
\email{stefan.dietze@gesis.org}
\orcid{0009-0001-4364-9243}
\affiliation{%
  \institution{GESIS - Leibniz Institute for the Social Sciences}
  \city{Cologne}
  \country{Germany}
}

\author{Ran Yu}
\email{ran.yu@gesis.org}
\orcid{0000-0002-1619-3164}
\affiliation{%
  \institution{GESIS - Leibniz Institute for the Social Sciences}
  \city{Cologne}
  \country{Germany}
}

 \renewcommand{\shortauthors}{}

\begin{abstract}
The evolution of search engine interfaces and functions, especially the increasing integration of Large Language Models (LLMs), reshapes how users access, engage with, and make sense of information. This study investigates how interactions with news-related information are affected, where shifts in information behavior can have substantial downstream effects on public discourse and democratic processes.
We conducted a preregistered, crowdsourcing user study ($N = 367$), asking participants to engage with information on a current news topics to write an assessment of it for a friend, who values their perspective. For that, they had access to either ten-blue-links (ranked search results only), advanced-features (ranked search results and features like top stories and AI overviews), or AI mode search (chat-based with text output and links to sources). 
We did not find evidence for tool differences in immediate search outcomes (i.e., concept coverage, critical reasoning, reception by others, and uncertainty perception). However, exploratory insights suggest variance across topics and interactions between information access tools and participants’ prior topic understanding, as well as their engagement with the task, which warrant further investigation.
Additionally, we found a very high proportion of zero-click searches in the AI mode condition (86\%), where participants only engaged with the generated output and did not click on any links to external sources. We discuss the distinct responsibility this highlights for search engines that offer LLM-driven features for news-related queries.
\end{abstract}





\maketitle
\section{Introduction}
\label{sec:intro}

Reliable access to news is central to democratic well-being, and in today’s information ecosystem, search engines play a powerful role in shaping that access, being one of the key intermediaries between news providers and the public~\cite{trielli_search_2019a, wojcieszak_avenues_2022, ulloa_search_2024, bentley_understanding_2019, kleisnielsen_dealing_2018, nielsen_concentration_2022}.
In recent years, search engine interfaces have gone through substantial changes, from ten-blue-links to an increasing amount of features that highlight and synthesize information from search results, to make it easier to find the desired information~\cite{mirandasantos_taxonomy_2026, oliveira_evolution_2023, arguello_task_2012, arguello_aggregated_2017}.
These changes, particularly the introduction of Large Language Model (\textbf{LLM})-driven features, substantially impact how people search and interact with information, such as where they focus their attention, their judgment of credibility, and their likelihood of clicking on external sources~\cite{bink_featured_2022, gleason_google_2023, allawati_eye_2026, fubel_rankings_2023, tober2022zero, khosravi_impact_2026, chapekis_investigating_2026}.

At the same time, many people started turning directly to LLM-based chatbots, rather than search engines, for information seeking~\cite{chatterji_how_2025}. 
In response, search engine providers have started introducing \textit{AI mode} interfaces that allow users to search via \textit{Retrieval Augmented Generation} (\textbf{RAG})-based chatbots, which generate natural-language answers by synthesizing model-generated content with retrieved information, providing links to external sources~\cite{_google_aimode_2025, _copilot_2025, _duckai_, _yahooscout_}.

However, when dealing with time-sensitive and ambiguous information, such as recent events and news, LLMs and RAG-based systems were found to misrepresent content and have substantial sourcing issues (e.g., incorrect attributions, unsupported claims, fabricated links)~\cite{fletcher2025news}, to expose users to a narrower and more biased set of sources than conventional aggregators~\cite{minici_auditing_2025}, and to fall short in covering the breadth of relevant concepts linked to a topic~\cite{kirsten_characterizing_2025}. 
These system limitations are compounded by broader concerns regarding the negative impacts of using LLM-based chat interfaces for inquiry and learning tasks~\cite{shah_situating_2022, messeri_artificial_2024, delikoura_superficial_2025, kim_algorithm_2026, maynard2026aicognitivetrojanhorse}. 
Indeed, recent research has found that, compared to a traditional search engine, engaging with information through an LLM leads to shallower understanding, among other negative downstream effects~\cite{melumad_experimental_2025}.





In light of this evidence, it is crucial to understand how the rapid evolution of search interfaces and the uptake of LLM and RAG systems for searching affect interactions with and understanding of news. This is especially important because news information is often uncertain, debated, and rapidly evolving, while ensuring that the public is well-informed about news-related issues is of great societal importance.
To approach this issue, we conducted a preregistered\footnote{Study repository that contains the preregistration, study material, assessment evaluation prompts, and data: \url{https://osf.io/yprnz/overview?view_only=9570e5bb3b374d9db04e2f4c9d7c0f8a}~\label{foot:osf}}, between-subjects, crowdsourcing user study, investigating how engaging with information on current news topics via different means affects information interaction processes and outcomes.
Specifically, we investigated differences between the following three information access tool conditions (see Figure~\ref{fig:tool_conditions}): 
\begin{enumerate}
    \item \textbf{Ten-blue-links.} Participants had access to a search engine that only displays ranked search results, but no additional features.
    \item \textbf{Advanced-features.} Participants had access to a search engine with advanced features, such as knowledge panels, AI overviews, and top stories.
    \item \textbf{AI mode.} Participants had access to a chat-based tool that provides text output with links to sources.
\end{enumerate}




In our study, we asked participants to use the assigned tool to improve their understanding of information related to the assigned news topic so that they could provide a \textbf{written assessment} of the news topic for a friend who values their perspective. Aiming for high ecological validity by creating a scenario that closely reflects real-world settings, participants could freely access information using the assigned information access tool, and we logged their \textbf{information interactions}.


With this paper, we make the following contributions:
\begin{itemize}
    \item \textbf{User study insights}
    on how ten-blue-links, advanced-features, and AI-mode search shape the processes and outcomes of interactions with news-related information. While we found no cross-topic information access tool differences, exploratory insights revealed topical variance, and suggested interactions between the tool and participants' self-reported prior understanding, and devotion to the task. We found high proportions of zero-click searches in the AI mode condition, which has implications for societal information resilience and the role and responsibility of information access systems.
    \item \textbf{Study material}, including a detailed preregistration, task instructions, questionnaire items, and scoring schemes with corresponding prompts to evaluate high-level information interaction outcomes, like critical reasoning, from short texts provided by the participants. All material can be found for replication and reuse at Link in Footnote~\ref{foot:osf}.
    \item \textbf{Dataset}, including questionnaire responses, search and chat interaction measures, written assessments and their critical reasoning, concept coverage, and perception by others ratings, publicly available at Link in Footnote~\ref{foot:osf}.
\end{itemize}


\section{Related Work}
\label{sec:relatedwork}
In the following, we provide an overview of related work on the evolution of search interfaces and its impact on search behavior and outcomes, and describe how this body of research motivated this study.

\begin{figure*}[!h]
    \centering
    \includeinkscape[width=1\linewidth]{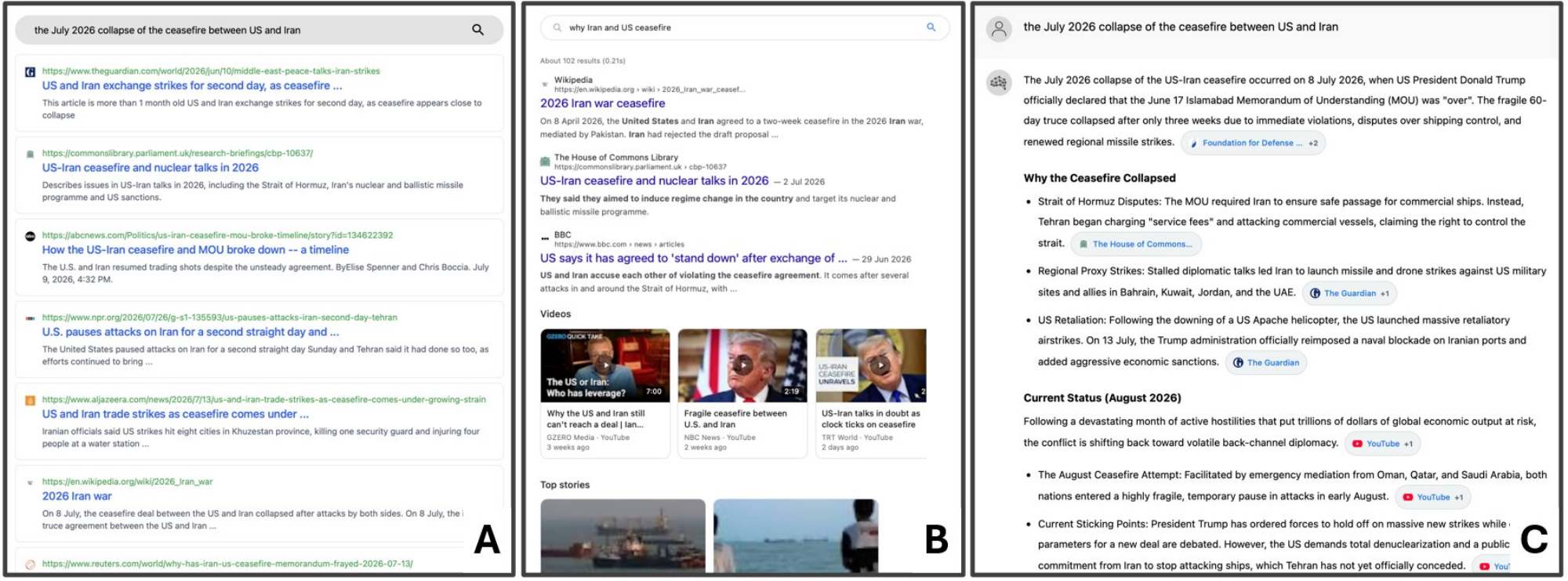}
    \caption{Information access tool conditions. Example screenshots of the ten-blue-links (A), advanced-features (B), and AI mode (C) interfaces for \textit{US Iran ceasefire collapse} topic from our study platform (taken on August 10, 2026).}
    \label{fig:tool_conditions}
\end{figure*}

\myparagraph{The Evolution of Search Interfaces}
Search Engine Result Pages (SERPs) of widely used search engines look very different from how they used to look a few years ago. 
Instead of a ranked list with ten search result titles and corresponding snippets (ten-blue-links, see Figure~\ref{fig:tool_conditions}, A), users are now presented with ever-evolving interface features~\cite{mirandasantos_taxonomy_2026, oliveira_evolution_2023}.
The appearance of these features often depends on the users' search intent, as inferred from their search query~\cite{mirandasantos_different_2026}. 
For example, question queries might trigger \textit{AI overviews} with direct answers, while searches for news topics often trigger \textit{top stories}, featuring articles by news outlets (see Figure~\ref{fig:tool_conditions}, B).
Such features are intended to improve the efficiency of web search, exposing users to what they need with as little required user effort as possible~\cite{_just_2026} (search engine revenue maximation is likely to be an additional motive~\cite{ng_ai_2026, agarwal_impact_2026, khosravi_impact_2026}).

Reinforcing the role of search engines as information gatekeepers, these features have a profound impact on web traffic and contribute to a rise in \textit{zero-click} searches, in which participants do not click on any links to external sources~\cite{fubel_rankings_2023, gleason_google_2023, tober2022zero}. 
The rollout of AI overviews had a particularly strong impact, substantially increasing the proportion of zero-click searches and reducing traffic to original sources~\cite{khosravi_impact_2026, agarwal_impact_2026, chapekis_investigating_2026}.

In addition to SERPs with various features (many of which are now LLM-driven), search engines are increasingly offering full \textit{AI mode} interface options. 
Based on Retrieval-Augmented Generation (RAG), users can search for information by interacting with a chatbot that synthesizes information into fluent text answers, accompanied by linked, clickable sources~\cite{_google_aimode_2025, agarwal_impact_2026, pathiyancherumanal_walert_2024} (see Figure~\ref{fig:tool_conditions},~C).


\myparagraph{Impact on Search Behavior and Outcomes}
By synthesizing information for users, advanced SERP features and LLM-driven search interfaces can make search more efficient, helping users find what they need more quickly and with less cognitive effort.
However, these features often weaken or obscure cues about sources and context, limiting users’ awareness of the broader knowledge space and hindering their ability to assess \textit{information uncertainty}. 
By this term, we do not refer to the uncertainty of the user, which can stimulate and be reduced through information seeking~\cite{vandersluis_wanting_2025}, but to uncertainty as a property of the available topical information, for instance because it is incomplete, evolving, has weak evidence, or can be interpreted from different perspectives~\cite{rieger_infuse_2026}. 
Advanced SERP features and LLM-driven search interfaces can further encourage \textit{cognitive offloading}, since users are learning to rely on the system to perform core epistemic tasks, like finding, evaluating, and synthesizing information, on their behalf~\cite{bink_featured_2022, smith_knowledgecontext_2019, shah_situating_2022, maynard2026aicognitivetrojanhorse, risko_cognitive_2016, haider_invisible_2019, rieger_responsible_2024}. 
LLM-driven features or interfaces specifically can create an \textit{illusion of understanding}, leading users to believe that they understand a topic better than they actually do~\cite{messeri_artificial_2024, cruz_illusions_2026}.
The fluency, helpfulness, perceived neutrality, and sycophancy (i.e., adjusting responses to align with user beliefs, even if they are not correct~\cite{sharma_generative_2024}) of LLM output can reduce users’ \textit{epistemic vigilance}, causing them to be more trusting and less critical when engaging with the information the system presents to them~\cite{maynard2026aicognitivetrojanhorse, sun_be_2026}.

Recent research supports this notion, showing that users approach LLM-driven chat tools differently than search engines~\cite{lichtenegger_comparative_2026, trippas_what_2024, trippas_adapting_2025a}. For instance, \citet{lichtenegger_comparative_2026} observed that, instead of the \textit{browse and verify} philosophy applied for search engines, chat tools are used with a \textit{delegate and consume} philosophy, prioritizing efficiency over reliability. 
A similar pattern was observed in a series of user studies by~\citet{melumad_experimental_2025}, in which participants were asked to learn about a topic and create advice based on what they learned. 
The authors observed that individuals using a chat tool spent less time exploring information and writing advice than those using a traditional search interface. Crucially, they also observed downstream effects on advice quality and adoption, where the advice written by people who used a chat tool reflected a shallower understanding and was less likely to be adopted by others~\cite{melumad_experimental_2025}.

\myparagraph{Research Gap} The outlined observations from related work indicate that the evolution of search interfaces, and especially the shift towards LLM-driven information access, substantially reshapes how users engage with and make sense of information. 
However, it is not yet clear how this shift affects interactions with news, where information tends to be dynamic and uncertain due to time-sensitivity and differing interpretations, and where changes in information behavior can have substantial consequences for public discourse and democratic well-being.







\section{Methodology}
\label{sec:methodology}
\begin{figure}[!h]
    \centering
    \includeinkscape[width=1\linewidth]{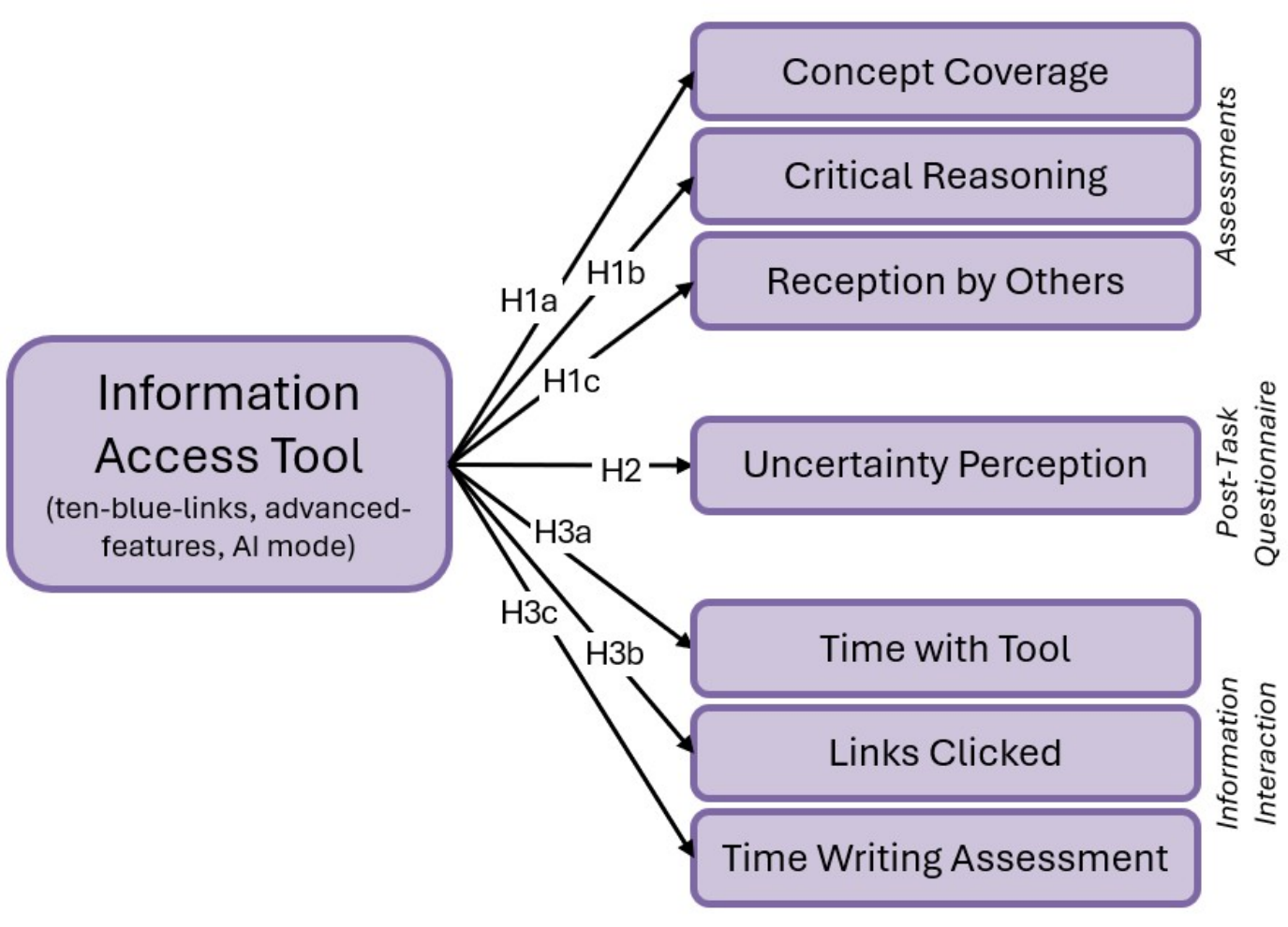}
    \caption{Overview of independent (left) and dependent variables (right); Arrows indicate relationships tested in hypothesis testing.}
    \label{fig:variable_overview}
\end{figure}

We conducted a preregistered, between-subjects, crowdsourcing user study, in which participants were assigned one of three current news topics and one of three information access tool conditions (see Figure~\ref{fig:tool_conditions}): \textbf{Ten-blue-links} (a search engine that only displays ranked search results),
\textbf{advanced-features} (a search engine with ranked results and features, such as AI overviews and top stories),
\textbf{AI mode} (a chat-based search tool that provides text output with links to sources). 
We asked them to use the tool to improve their understanding of information related to the assigned news topic, to subsequently provide a written \textbf{assessment} of the related information for a friend who wants to improve their understanding and values their perspective (see Section~\ref{sec:method:procedure}). 
Investigating the effect of the \textbf{information access tool} on the \textbf{assessment}, participants' \textbf{uncertainty perception}\footnote{In the preregistration, we referred to this variable as uncertainty awareness. We later realized that this term is misleading, as awareness would require reference to the actual level of topical uncertainty. For our implementation of this variable, uncertainty perception is the more appropriate term.\label{foot:uncertainty}}, and their \textbf{information interactions}, we tested the following seven preregistered hypotheses (see Figure~\ref{fig:variable_overview}):

 \begin{itemize}[left=0pt]
            

             \item \textbf{H1:} The written assessments of participants who access information via ten-blue-links search and advanced-features search 
             \begin{itemize}
                \item \textbf{(a)} \textbf{cover more relevant concepts}
                \item \textbf{(b)} \textbf{reflect higher levels of critical reasoning}
                \item \textbf{(c)} \textbf{are rated more positively by others}
                \end{itemize}
             than the written assessments of participants who access information via AI mode.
    
            \item\textbf{H2:} Participants who access information via ten-blue-links search and advanced-features search \textbf{perceive higher levels of information uncertainty}\footnote{Diverged from the formulation of H2 in the preregistration, see Footnote~\ref{foot:uncertainty}.}  than participants who access information via AI mode.


            \item\textbf{H3:} Participants who access information via ten-blue-links search and advanced-features search 
            \begin{itemize}
                \item \textbf{(a)} \textbf{spend more time engaging with the tool}
                \item \textbf{(b)} \textbf{click on more links}
                \item \textbf{(c)} \textbf{spend more time writing the assessment}
            \end{itemize}
            than participants who access information via AI mode.


        \end{itemize}

\subsection{Material}
\label{sec:method:material}

\myparagraph{News Topics}
We selected three current news topics on the day before data collection from the \textit{Eurotopics} press roundup\footnote{\url{https://www.eurotopics.net/}\label{foot:eurotopics}}, a project of Germany's Federal Agency for Civic Education that highlights curated political, economic, or social issues discussed in Europe on a daily basis.  
Our selection criteria were based on \textit{recency} (topics published no earlier than three days before data collection), \textit{event-relation} (topics referring to events that occurred in the days before, with ongoing reporting and debate), and \textit{diversity} (topics referring to events that are not directly related to each other). 
This led to the following selection: 
\begin{itemize}[left=0pt]
    \item Coalition of the Willing summit in Paris~\cite{eurotopics_coalition_2026}
    \item Hungarian constitutional amendment to remove the president~\cite{eurotopics_hungary_2026}
    \item July 2026 collapse of the ceasefire between US and Iran~\cite{eurotopics_iran_2026}
\end{itemize}

\myparagraph{Study Platform and Information Access Tools}
All data was collected via an online platform we customized to our needs, based on an open-source project\footnote{\url{https://github.com/JamshedK/fixednessEvalution/tree/full_study_update}} that integrates questionnaires, information access tools, and information interaction logging.
For the ten-blue-links and advanced-features search we used the \textsc{Google Search API}, but disabled all additional features for the ten-blue-links condition, and for the AI mode we used the \textsc{Google AI Mode API}, both provided by SerpApi\footnote{\url{https://serpapi.com/}} (see Figure~\ref{fig:tool_conditions}).


\myparagraph{Uncertainty Perception Questionnaire}
We measured participants' topical uncertainty perception with a questionnaire, adapted from the Public Understanding of Scientific Uncertainty (PUSU) scale~\cite{beets_mixedmethods_2025}. From this scale, we focused on three relevant sources of uncertainty in the context of news topics: different interpretations, evolving knowledge, and uncertainty about the future. 
For each of these, we adapted two items from the corresponding PUSU items (negatively coded), for which participants were asked to report their agreement on a seven-point Likert scale from \textit{strongly disagree} to \textit{strongly agree}: \textbf{Interpretation: } (1) Understanding what is going on around \texttt{<topic>} is easy and straightforward; (2) Well-informed people would all share similar opinions about \texttt{<topic>}; 
\textbf{Evolvement: } (3) With the information currently available it is possible to fully understand \texttt{<topic>}; (4) The current societal understanding of \texttt{<topic>} is unlikely to change over time; 
\textbf{Future: } (5) The long-term consequences of \texttt{<topic>} are easy to predict; (6) When all facts about \texttt{<topic>}  were known, there would be broad consensus on how to act on them.

\subsection{Procedure}
\label{sec:method:procedure}
We collected all data on July 16, 2026, recruiting participants via \textit{Prolific}.\footnote{\url{https://www.prolific.com/}} 
To ensure data quality, participants had to pass three attention checks in which they were instructed which response to select, one in the pre-task and two in the post-task questionnaire. All variables are described in Table~\ref{tab:variables}, and details on the evaluation of the assessments are provided in Section~\ref{sec:method:material:assessmenteval}. The full set of questions and task instructions are available in our repository (link in Footnote~\ref{foot:osf}). 
The user study followed the procedure below, which was approved by the \textit{anonymous} ethics committee:
\begin{itemize}[left=0pt]
\setlength\itemsep{0.5em}
    \item[] \textbf{Step 1.} After providing informed consent to participate in this study, participants were assigned one of the three news \textbf{topics} and one of the three \textbf{information access tool} conditions. We asked them to report their level of \textbf{prior understanding} about the assigned topic.
    
    \item[] \textbf{Step 2.} We presented the following task instruction: 
    
    \fbox{%
  \parbox{0.98\linewidth}{\textit{Imagine a friend reaches out to you for your assessment of what is currently happening around \texttt{<topic>}. The friend has limited knowledge about \texttt{<topic>}, and is interested in improving their overall understanding, for which they value your perspective.
    You agree to write a short assessment. Before doing so, you have the opportunity to strengthen your own understanding by using the \texttt{<tool>} provided in the next step. You can use it as you normally would, exploring the topic by issuing different queries/prompts and clicking on links to view linked articles. 
    Once you feel sufficiently informed, you can proceed to the next step, writing your assessment. You will no longer have access to the \texttt{<tool>}.}}}

   \item[] \textbf{Step 3.} We redirected participants to the assigned information access tool. They could have as many interactions as they wanted, and had to issue at least one prompt/query before proceeding to the next step. We logged their \textbf{information interactions}, including users' queries/prompts and clicks, as well as system outputs.
   
    \item[] \textbf{Step 4.} We asked them to write the \textbf{assessment}: 
    
    \fbox{%
  \parbox{0.98\linewidth}{\textit{Please write a few sentences that you would share with a friend who asked you for your assessment of what is happening around \texttt{<topic>}. 
    Your assessment will be shared with people who have limited prior knowledge about \texttt{<topic>}, so please write it in a clear and concise way.
    Please write the assessment yourself, based on your research, without using an external AI tool or search engine.}}}
    
    \item[] \textbf{Step 5.} In the final step, we asked them to fill the \textbf{uncertainty perception} questionnaire.
    For exploratory purposes, we further asked questions about their \textbf{task and tool experience}, and \textbf{self-evaluation of their assessment}.
    We provided a debriefing to explain the focus of the study, and participants had the option to provide feedback.
    Lastly, we asked participants to self-declare whether they have used an AI tool or search engine external to the study platform to write their assessment, and whether they \textbf{took notes} when engaging with the tool. 
    We informed them that their honest response is important for the correct interpretation of the study results and will not affect their successful task completion and reward. 
    On average, study completion took 18 minutes 45 seconds ($sd = 8~min~22~sec$), of which 5 minutes 35 seconds ($sd = 4~min$ $9~sec$) were spent engaging with the assigned information access tool. Participants received \pounds 4.77 for completing the study, resulting in a mean hourly reward of \pounds 15.26.
\end{itemize}

\begin{table}[htbp]
\centering
\small
\caption{Description of independent (IV), dependent (DV), and exploratory (expl) variables.}
\label{tab:variables}
\begin{tabular}{p{0.04\linewidth} p{0.28\linewidth} p{0.52\linewidth}}
\toprule
& \textbf{Variable} & \textbf{Description} \\
\midrule
IV &\textbf{Information access tool} & One of ten-blue-links, advanced-features, and AI mode search (see Section~\ref{sec:method:material}). \\
\midrule 
DV &\textbf{Concept coverage} & Proportion of all relevant concepts per topic (from all assessments) mentioned in a given assessment (range: 0-1, see Section~\ref{sec:method:material:assessmenteval}). \\

DV &\textbf{Critical reasoning} & Level of critical reasoning in a given assessment (range: 0-7, see Section~\ref{sec:method:material:assessmenteval}). \\

DV &\textbf{Reception by others} & Mean rating of a given assessment by others (range: 1-7, see Section~\ref{sec:method:material:assessmenteval}). \\

DV &\textbf{Uncertainty perception} &  Perceived level of topical uncertainty (range: 1-7, see Section~\ref{sec:method:material}). \\

DV &\textbf{Time with tool} & Time spent engaging with the tool, in seconds. \\

DV &\textbf{Links clicked} & Number of links clicked while engaging with the tool. \\

DV &\textbf{Time writing assessment} & Time spent writing the assessment, in seconds. \\
\midrule 
expl &\textbf{Topic} & One of \textit{Coalition of the Willing summit}, \textit{Hungarian constitutional amendment}, and \textit{US–Iran ceasefire collapse} (see Section~\ref{sec:method:material})\\
expl &\textbf{Prior understanding} & Level of self-reported topic understanding, prior to the information interaction (range 1-7). \\
expl &\textbf{Self-evaluation of assessment} & Mean response to the assessment self-evaluation questions (range 1-7).\\
expl &\textbf{Task and tool experience} & Mean response to the task and tool experience questions (range 1-7).\\
expl &\textbf{Note taking} & Reported note taking behavior during the task (yes, no). \\
\bottomrule
\end{tabular}
\end{table}

\subsection{Assessment Evaluation}
\label{sec:method:material:assessmenteval}

To evaluate the written assessments, we used different methods to determined three scores: (i) concept coverage, (ii) critical reasoning, and (iii) reception by others.

\myparagraph{Concept coverage.}
    To measure the proportion of concepts covered in participants assessments, we used \textsc{LlooM}~\cite{lam_concept_2024}, an LLM-based analysis tool that extracts high-level concepts. We used the tool with different locally deployed LLMs for three steps:
    \begin{enumerate}[left=0pt]
        \item \textit{Extracting concepts}: Per topic, we provided all assessments. LLooM then
        suggests concepts found across the different assessments, along with an inclusion criterion (e.g., \textit{Civilian Impact: Does the text mention civilian suffering or casualties due to ceasefire collapse?}), by distilling (\textsc{mistral:7b-instruct}), clustering (\textsc{nomic-embed-text}), and synthesizing (\textsc{qwen2.5:14b}) the assessment content. 
        \item \textit{Selecting concepts}: We manually selected relevant concepts from those suggested by the tool, discussing them among three researchers and an expert in international relations to verify their relevance.\footnote{The selected concepts and scoring questions per topic are available in our repository.}
        \item \textit{Scoring assessments}: The manually selected concepts are then used as labels to classify the written assessments in the scoring step (\textsc{mistral:7b-instruct}), based on whether the assessment covers a given concept. After inspections of the scoring results, we set the threshold to add a concept as \textit{mentioned} in the assessment to the Lloom score of $0.75$.
    \end{enumerate}

      The final concept coverage score was defined as the proportion of all relevant concepts per topic, mentioned in a given assessment (for an example, see Table~\ref{tab:assess_eval_example}).
      We verified scoring quality by manually scoring 21 assessments (7 per topic, 6\% of all assessments) using the \textsc{Lloom} inclusion criteria, finding reasonable agreement in concept coverage (Krippendorff's $\alpha$ = 0.72).



    \myparagraph{Critical reasoning.} 
    We scored critical reasoning on a range of zero to seven, topic-wise and in batches of ten assessments, using \textsc{mistral-small3.2:latest} deployed locally on institutional servers. 
    Evaluation based on a sample of 21 assessments (7 per topic, 6\% of all assessments) indicated reasonable agreement with human scoring (Krippendorff's $\alpha$ = 0.76). 
    To develop the scoring scheme and prompt, we initially coded 10 randomly selected assessments with three researchers, using the \textit{reasoning using evidence, argumentation, and synthesis} facet of the assessment framework by \citet{molerov_relationship_2026}.
    We then compared and discussed the ten assessments, to revise the scoring scheme to fit our requirements and to reach consensus on their final scores. 
    Under the revised scoring scheme, one point was awarded for meeting each of the following criteria: (1) Clearly identifies the topic; (2) Explicitly states the author's own judgement or stance; (3) Supports this judgement with reasoning; (4) Describes the perspective of at least one party involved in or affected by the topic; (5) Describes the perspectives of two or more parties with differing viewpoints; (6) Weighs these different perspectives against each other; (7) Provides a clear conclusion. 
    Each assessment could therefore receive up to seven points (for an example, see Table~\ref{tab:assess_eval_example}).


\begin{table}[htbp]
\centering
\small
\caption{Illustrative evaluation of concept coverage and critical reasoning for a participant’s assessment on the \textit{US-Iran ceasefire collapse} topic.}
\begin{tabular}{p{0.28\linewidth} p{0.67\linewidth} }
\toprule
\textbf{Assessment} &  \textit{The ceasefire seemed to degrade as Iran retaliated against the US. A lot of the conflict seems to centre around the maritime area of the Strait of Hormuz. The US blamed Iran for delaying ships and traffic through the strait. At the same time, Iran blame the US for bringing the fight to them in the first place. War huh? What is it good for. Absolutely nothing.} \\
\midrule
\textbf{Concept coverage} & 0.28 (5 of the 18 relevant concepts on the \textit{US–Iran ceasefire collapse} topic are covered: \textit{Unresolved Tensions}, \textit{Ceasefire Violations}, \textit{Strait Control Issues}, \textit{Military Conflict}, \textit{Shipping Disruption}) \\
 \textbf{Critical Reasoning} &  5 (5 of 7 criteria are met: 1, 2, 4, 5, 7) \\
\bottomrule
\end{tabular}
\label{tab:assess_eval_example}
\end{table}

    \myparagraph{Reception by others.}
    To measure downstream effects of the written assessments on how they are perceived by others, we conducted a separate study with a different participant group during the two days following data collection for the main study.\footnote{A detailed description of this study and its procedure can be found in the preregistration, in our repository.} 
    Each participant was asked to rate three assessments on each of the three topics (nine assessments overall), by stating their agreement with the following statements, adapted from ~\citet{melumad_experimental_2025}, on a seven-point Likert scale: (1) I find this assessment very helpful to better understand \texttt{<topic>}; (2) This assessment is very informative; (3) It seems my friend put a lot of effort into formulating this assessment; (4) I trust this assessment; (5) I would be very likely to share this assessment with a friend who wants to gain a better understanding of \texttt{<topic>}.
    For study completion, participants took on average 9 minutes 43 seconds and received \pounds 2.30, resulting in a mean hourly reward of \pounds 14.20.

    For each assessment, we aimed to collect three evaluations. We recruited 156 participants as evaluators, of whom six failed one or more attention checks. The ratings from the remaining 150 participants were considered for calculating the \textit{reception by others} scores. Because of the way assessments were assigned, some assessments were evaluated by more than three raters. For these cases, we selected three evaluations by random drawing so that the \textit{reception by others} score of each assessment was based on the same number of ratings. 
    We observed considerable variance between the three ratings per evaluation statement, with a mean standard deviation of $sd = 1.19$ (Krippendorff’s $\alpha = 0.18$).
    The \textit{reception by others} score was calculated for each assessment by first taking the median rating for each of the five evaluation statements and then averaging these medians across statements.
\subsection{Description of the Sample}
An a-priori power analysis using \textsc{G*Power}~\cite{faul2009statistical} indicated a required sample size of 375 participants to observe small to moderate effects of the information access tool on the dependent variables. 
The study was completed by 426 participants, of which 59 were excluded from data analysis because they either failed one or more of the attention checks ($n = 17$), declared to have used an external AI tool ($n = 6$) or search engine ($n = 34$) while writing the assessment, revoked their consent to participate ($n = 1$), or wrote the assessment in a different language than English ($n = 1$).

We conducted all data analysis presented in this paper on the remaining 367 participants. 
Of these, 33\% reported being between 18 and 27 years old, 37\% between 28 and 37, 16\% between 38 and 47, 9\% between 48 and 57, 4\% between 58 and 67, and 1\% 68 and above. Participants reported residing in 21 different countries across the EU, plus UK and Switzerland, with the largest shares residing in the UK (39\%), Poland (15\%), Spain (11\%), and Italy (10\%).
Between 36 and 46 participants completed the task per topic and tool condition (see Table~\ref{tab:pp_conditions}).

\begin{table}[htbp]
\centering
\small
\caption{Participants per topic and tool condition.}
\begin{tabular}{llr}
\toprule
\textbf{Topic} & \textbf{Tool} & $n$ \\
\midrule
\multirow{3}{*}{\shortstack[l]{July 2026 collapse of the cease- \\fire between US and Iran}} & ten-blue-links & 36 \\
 & advanced-features & 41 \\
 & AI mode & 40 \\
\midrule
\multirow{3}{*}{\shortstack[l]{Hungarian constitutional amend-\\ment to remove president}} & ten-blue-links & 39 \\
 & advanced-features & 46 \\
 & AI mode & 41 \\
\midrule
\multirow{3}{*}{\shortstack[l]{Coalition of the Willing \\ summit in Paris}} & ten-blue-links & 39 \\
 & advanced-features & 43 \\
 & AI mode & 42 \\
\bottomrule
\end{tabular}
\label{tab:pp_conditions}
\end{table}

\section{Results}
\label{sec:results}
Before presenting the results of hypotheses testing and exploratory analyses, we begin with a high-level overview of system outputs:
Participants in the ten-blue-links condition saw an average of 16 clickable links, compared to 25.5 in the advanced-features and 19.6 in the AI mode condition.
For the advanced-features condition specifically, AI overviews were triggered for only 7.6\% of all searches, while \textit{top stories}, featuring articles by media outlets, were shown for 60\% of all searches. 
These insights provide some context for interpreting the analyses presented in the remainder of this section.


\subsection{Hypotheses Testing}

To test the seven hypotheses (see Section~\ref{sec:methodology}), we conducted seven ANOVAs, and applied Holm-Bonferroni significance threshold correction~\cite{holm_simple_1979}. 

\begin{figure*}[!h]
    \centering
    \includeinkscape[width=1\linewidth]{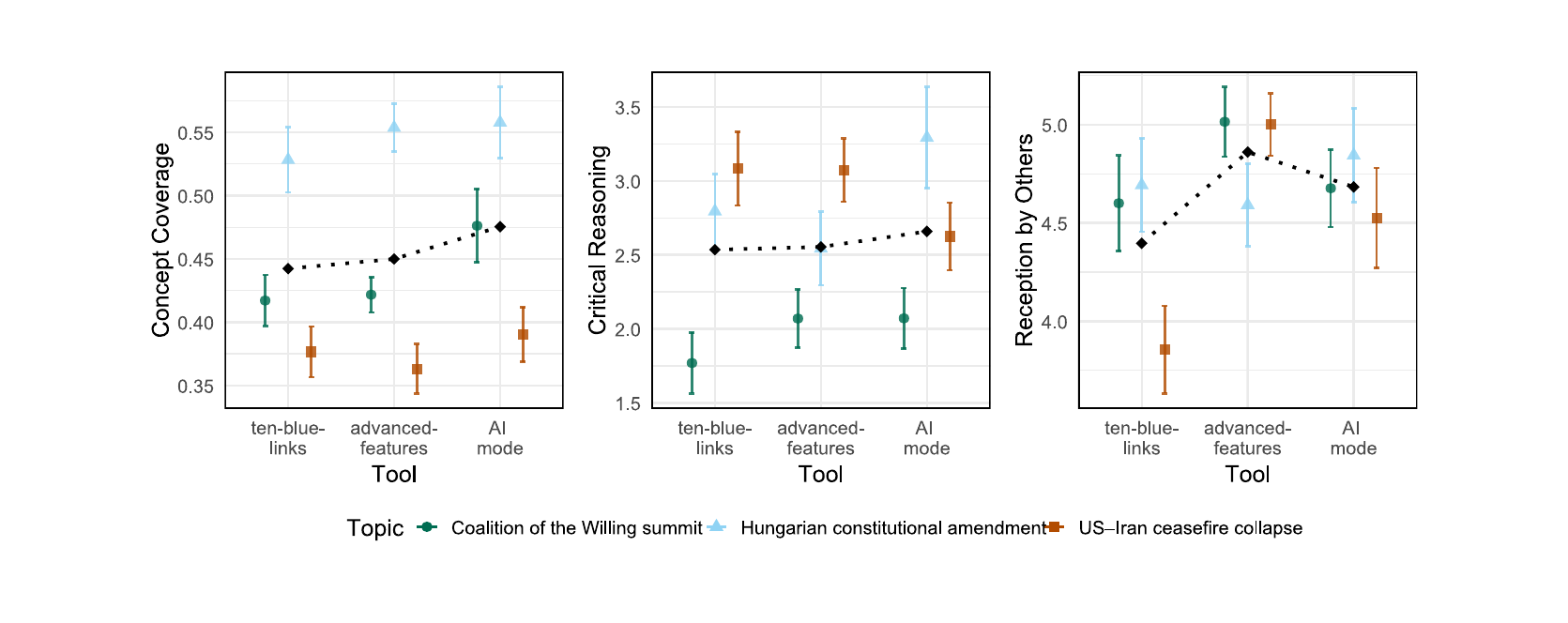}
    \caption{Assessments: Mean concept coverage (left), critical reasoning (middle), and reception by others (right) with 95\% confidence intervals per tool and topic. Black diamond points show the mean value per tool.}
    \label{fig:assessments}
\end{figure*}

\myparagraph{Assessments}
 For mean values of concept coverage, critical reasoning and reception by others per tool and topic, see Figure~\ref{fig:assessments}. 
 We found no evidence for tool differences in participants' \textbf{concept coverage} (H1a: $F (2, 364) = 1.44$, $p = .23$, $\eta^2 = .008$), and
\textbf{critical reasoning} (H1b: $F (2, 364) =~0.21$, $p = .81$, $\eta^2 =.001$).
While descriptive analysis indicated mean differences between the \textbf{reception by others} score of assessments written, the effect did not reach the Holm–Bonferroni corrected significance threshold of $\alpha = .01$ (H1c: $F (2, 364) = 3.4$, $p = .035$, $\eta^2 = .02$).

\setlength{\abovecaptionskip}{-15pt} 

\begin{figure}[!h]
    \centering
    \includeinkscape[width=0.73\linewidth]{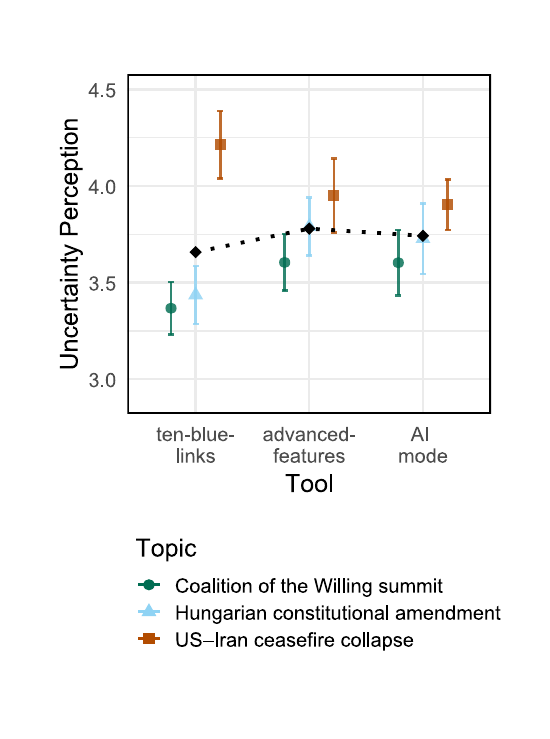}
    \caption{Mean uncertainty perception per tool and topic with 95\% confidence intervals. Black diamond points show the mean value per tool.}
    \label{fig:uncertainty}
\end{figure}

\myparagraph{Uncertainty Perception}
In Figure~\ref{fig:uncertainty}, we present mean values of uncertainty perception per tool and topic. 
We did not find evidence for an effect of the information access tool condition on participants' \textbf{uncertainty perception} (H2: $F (2, 364) = 0.43, p = 0.65, \eta^2 = .002$). 

\begin{figure*}[!h]
    \centering
    \includeinkscape[width=\linewidth]{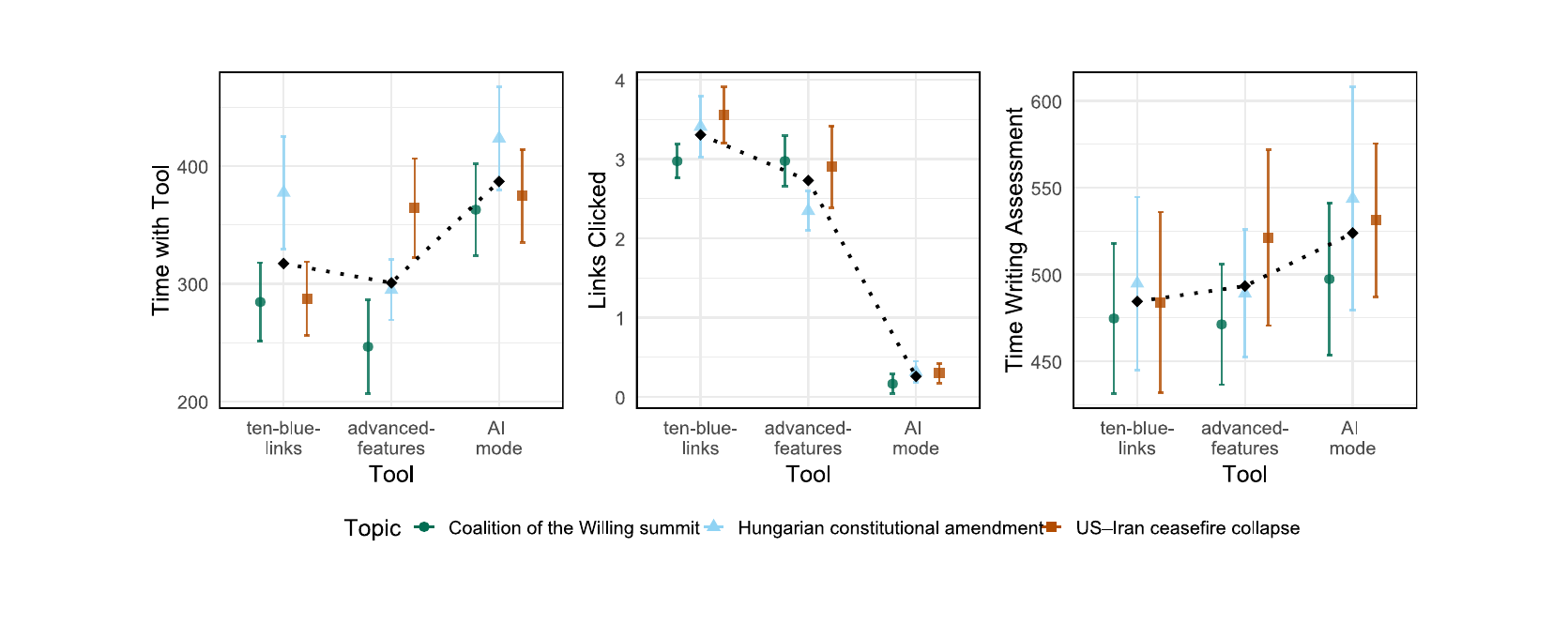}
    \caption{Information interaction: Mean time with tool (left), links clicked (middle), and time writing assessment (right) with 95\% confidence intervals per tool and topic. Black diamond points show the mean value per tool. }
    \label{fig:info_interaction}
\end{figure*}

\myparagraph{Information Interaction}
Figure~\ref{fig:info_interaction} presents mean values of time with the tool, links clicked, and time writing the assessment per tool and topic.
Descriptive analysis indicated that on average, participants in the AI mode condition spent more \textbf{time engaging with the tool} than those in the ten-blue-links and advanced features conditions. However, this effect, which would be contrary to our hypotheses, did not reach the Holm–Bonferroni corrected significance threshold of $\alpha = .008$ (H3a: $F (2, 364) = 4.27, p = .015, \eta^2 = 0.02$).
We found evidence for an effect of information access tool on the number of \textbf{links clicked}, where participants in the AI Mode conditions rarely clicked on links (H3b: $F (2, 364) = 89.8, p < .001, \eta^2 = 0.33$). 
Exploring the amount of zero-click searches, in which participants did not click on any links to external sources, we observed a proportion of 86.2\% in the AI mode condition, compared to 3.3\% in the ten-blue-links, and 13.1\% in the advanced-features condition. 
We did not find evidence for tool differences in the amount of \textbf{time spent writing the assessment} (H3c: $F (2, 364) = 0.58, p = .56, \eta^2 = .003$).

\setlength{\abovecaptionskip}{10pt}

\subsection{Exploratory Analyses}
\label{sec:results:exploratory}
In the following, we present insights from exploratory analyses of how topics, prior understanding, and note taking affect search outcomes and processes per tool, and of participants' self-evaluation of their assessments and task and tool experience.\footnote{Given that the focus of this work is on information access tool effects, we mainly focus on interactions between tool and exploratory variables}
Since these analyses were not preregistered, the findings should not be interpreted as evidence for effects.
Instead, they should be considered as additional insights that contribute to a more holistic understanding of our data and highlight promising directions for future research.


\myparagraph{Topics}
Descriptive analyses suggests that what topic participants were assigned had an impact on how the information access tool shaped information interaction processes and outcomes (see Figure~\ref{fig:assessments}, \ref{fig:uncertainty}, and~\ref{fig:info_interaction}). We thus explored interactions between tool and topic for all dependent variables. 
Despite the observed mean value differences, we found limited evidence for systematic topic-tool interactions on search outcomes and search processes in our data (see Table~\ref{tab:topic-tool_results}).

\begin{table}[htbp]
\centering
\caption{Exploratory analysis results for topic-tool interactions for search outcomes and processes (all DVs).}
\begin{tabular}{@{}lcccc@{}}
\toprule
\textbf{Variable} & \textbf{$F$ (4, 358)} & \textbf{$p$} & \textbf{$\eta^2$} \\
\midrule
Concept coverage & 0.52 & .72 & 0.006 \\
Critical reasoning & 2.01 & .09 & 0.02 \\
Reception by others & 2.28 & .06 & 0.02 \\
Uncertainty perception & 1.33 & .26 & 0.01 \\
Time with tool & 1.29 & .27 & 0.01 \\
Links clicked & 1.0 & .41 & 0.01 \\
Time writing assessment & 0.1 & .98 & 0.001 \\
\bottomrule
\end{tabular}
\label{tab:topic-tool_results}
\end{table}

\begin{figure}[!h]
    \centering
      \includeinkscape[width=\linewidth]
{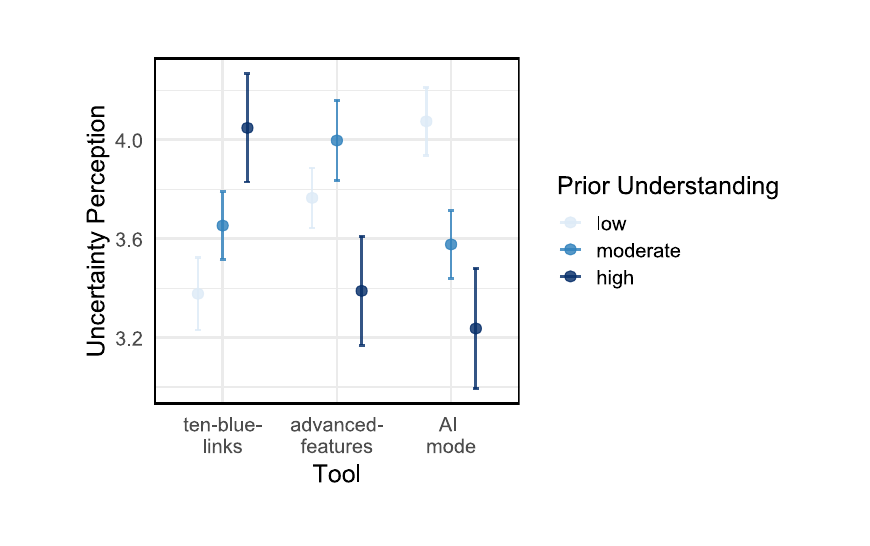}
    \caption{Mean uncertainty perception per tool and level of prior understanding with 95\% confidence intervals.}
    \label{fig:uncertainty_understanding}
\end{figure}

\setlength{\abovecaptionskip}{-10pt}
\myparagraph{Prior Understanding}
Of all participants, 39\% reported low, 41\% moderate, and 20\% high prior understanding.
We did observe different levels of self-reported prior understanding for the different topics, with participants assigned the topic \textit{US–Iran ceasefire collapse} reporting a higher prior understanding ($M = 4.48$, $SE = 0.15$) than those assigned \textit{Coalition of the Willing summit} ($M = 3.36$, $SE = 0.18$) and \textit{Hungarian constitutional amendment} ($M = 2.83$, $SE = 0.16$). Yet, across tools, we did not observe differences in prior understanding. 
To explore the impact of prior understanding on search processes and outcomes, we mapped the seven-point Likert scale responses to low (1,2), moderate (3,4,5), high (6,7) prior understanding.
While our analyses did not suggest any interactions between the assigned tool and participants' self-reported prior understanding on concept coverage, critical reasoning, and reception by others, they did suggest an interaction between tool and prior understanding for their uncertainty perception (see Figure~\ref{fig:uncertainty_understanding}; $F (2, 361) = 9.23, p < .001, \eta^2 = 0.05$). This effect persists when controlling for topic differences.
Of participants with high prior understanding, those in the AI mode perceived information on the topic to be least uncertain, and those in the ten-blue links condition as most uncertain. For participants with low prior understanding, we observed the exact opposite: highest uncertainty perception in the AI mode, and lowest in the ten-blue-links condition. For participants who reported moderate prior understanding, uncertainty perception was highest in the advanced-features condition.

\setlength{\abovecaptionskip}{+15pt}

\myparagraph{Note Taking}
We explored relations between reported note taking and search outcomes and processes.
Across tools, we observed equal proportions of note taking (46.2\% to 46.5\%).
Between topics, we saw a higher note taking proportion for \textit{Coalition of the Willing summit} (50\%) and \textit{Hungarian constitutional amendment} (52\%) than \textit{US–Iran ceasefire collapse} (37\%). 
We observed that participants who took notes, on average, spent more time with the tool (+56 seconds), clicked on more results (+0.49 clicks), and took longer to write their assessments (+2 minutes and 19 seconds), pointing to overall greater effort devoted to the task.
Exploratory analysis suggested that note taking was also linked to higher concept coverage ($F (1, 365) = 6.16, p = .01, \eta^2 = 0.02$) and better reception by others ($F (1, 365) = 6.8, p = .009, \eta^2 = 0.02$) of their assessments, but not critical reasoning 
and uncertainty perception.
Comparing mean concept coverage and reception by others for participants in the same tool condition, we observed the most pronounced differences in the AI mode condition (see Table~\ref{tab:note_taking}).

\begin{table}[ht]
\centering
\caption{Means and standard errors for concept coverage and reception by others for ten-blue-links, advanced-features, and AI mode, per reported note taking.}
\begin{tabular}{llcccc}
\toprule
      &                 & \multicolumn{2}{c}{Conc. coverage}
                          & \multicolumn{2}{c}{Rec. by others} \\
\cmidrule(lr){3-4} \cmidrule(lr){5-6}
\textbf{Tool} & \textbf{Notes} 
    & \textbf{Mean} & \textbf{SE} 
    & \textbf{Mean} & \textbf{SE} \\
\midrule
TBL    & No  & 0.43 & 0.02 & 4.18 & 0.19 \\
TBL    & Yes & 0.45 & 0.02 & 4.65 & 0.20 \\
AF & No  & 0.44 & 0.02 & 4.91 & 0.15 \\
AF & Yes & 0.46 & 0.02 & 4.80 & 0.15 \\
AI            & No  & 0.43 & 0.02 & 4.30 & 0.20 \\
AI           & Yes & 0.52 & 0.02 & 5.13 & 0.15 \\
\bottomrule
\end{tabular}
\label{tab:note_taking}
\end{table}

\myparagraph{Self-Evaluation of Assessments and Task and Tool Experience}
Our data did not indicate any differences between tools in participants overall self-evaluations of assessments ($F (2, 364) = 0.85, p = .43, \eta^2 = 0.005$) and task and tool experience ($F (2, 364) = 0.44, p = .64, \eta^2 = 0.002$). 
We also explored differences between the tools in how well the self-evaluation of assessments matched our assessment evaluation (concept coverage, critical reasoning, and reception by others). For that, we computed correlations between the self assessment and all three of our assessments for each of the three tool conditions (see Table~\ref{tab:self_eval}). Across tools, we observed small to moderate correlations, with differences between tools: In the ten-blue-links condition, self-evaluation correlates with critical reasoning levels only, while in the AI mode, it correlates with concept coverage and reception by others. 

\begin{table}[ht]
\centering
\caption{Correlation between self-evaluation of assessments and concept coverage, critical reasoning, and reception by others, for ten-blue-links, advanced-features, and AI mode.}
\begin{tabular}{lcccccc}
\toprule
            & \multicolumn{2}{c}{Conc. coverage}
                          & \multicolumn{2}{c}{Crit. reasoning} & \multicolumn{2}{c}{Rec. by others}\\
\cmidrule(lr){2-3} \cmidrule(lr){4-5} \cmidrule(lr){6-7}
\textbf{Tool}  
    & \textbf{r} & \textbf{p} 
    & \textbf{r} & \textbf{p} 
    & \textbf{r} & \textbf{p}\\
\midrule
TBL  & -0.03 & .74 & 0.2 & .03 & -0.08 & .39 \\
AF   & 0.06 & .51 & 0.16 & .06 & 0.17 & .05 \\
AI   & 0.24 & .007 & 0.13 & .16 & 0.3 & <.001 \\

\bottomrule
\end{tabular}
\label{tab:self_eval}
\end{table}






\section{Discussion}
\label{sec:discussion}
We conducted a preregistered user study to investigate differences in search outcomes and processes between people who search for news via ten-blue-links, advanced-features, or AI mode search. 
In the following, we discuss our findings in the context of related work, their implications, describe the limitations of this study, and outline directions for future research.

\myparagraph{Effects on Search Outcomes}
We did not find any cross-topic effects of information access tool on search outcomes.
Specifically, we did not find differences in \textbf{concept coverage}, \textbf{critical reasoning}, and \textbf{reception by others} of the assessments written by participants in the ten-blue-links, advanced-features, and AI mode conditions, thus no evidence for H1a, H1b, and H1c. 
These observations are not consistent with findings by~\citet{melumad_experimental_2025}, who did observe shallower learning and worse reception by others of advice written by people who searched for information using an LLM compared to a search engine. However, the authors only investigated one topic per study, with up to $N = 2016$ participants completing the task for the same topic, while we were interested in cross-topic effects, investigating three topics and observing broad between-topic variations in search outcomes. These variations might have been caused, for instance, by differences between topics in mean prior understanding, information complexity, as well as topic sensitive search outcome measures.  
Further, \citet{melumad_experimental_2025} investigated procedural information needs (e.g., how to plant a vegetable garden), rather than factual searches on news topics, which have comparatively higher societal relevance and might be handled with special care, both by information access systems and study participants~\cite{ulloa_search_2024}.
Our exploratory insights into the relationship between note taking, effortful task engagement, and search outcomes further emphasize the importance of users’ approach to the task. We observed the most pronounced differences in the AI mode, where the assessments of participants who reported note taking showed higher concept coverage and better reception by others.
These observations highlight that types and topics of information needs, along with how users engage with them, seem to have a non-negligible impact on how different information access tools, and AI mode search in particular, shape search outcomes.


Regarding participants' \textbf{uncertainty perception}, we did not find evidence for information access tool differences, and thus H2. However, exploratory analysis suggested an interaction effect with participants' prior understanding, where we observed opposing trends of uncertainty perception per tool for participants with high compared to low prior understanding. This observation extends existing findings on the influence of topic familiarity and prior understanding on search outcomes and processes in scenarios with both traditional ranked results and an LLM-based chat interface~\cite{mayerhofer_blending_2025, capra_how_2023, yang_search+chat_2025}. 
A possible explanation for our observation is that different information access tools may reveal information uncertainties in ways that are not equally accessible to users with different levels of prior topic understanding. 
For users with low prior understanding, fluent and synthesized LLM outputs (as in the AI mode) might make previously unknown topical nuances and uncertainties accessible and easy to grasp. 
In contrast, users with high prior understanding may gain less new insight from such synthesized output, while the ten-blue-links format could introduce them to new perspectives and topic complexities by providing access to different original sources. 
Yet, the markers of variance and uncertainty in a ten-blue-links format may require some degree of topical understanding to notice and interpret.
Due to the exploratory nature of our investigation into prior understanding effects, and since we relied on a self-report measure, this theory warrants further investigation. Future studies should employ more robust approaches to measure prior understanding and investigate how uncertainty perceptions change during the search process with different information access tools.

Exploring tool differences in how well participants' self-evaluation of their assessment matched our evaluation, we observed that in the ten-blue-links condition, self-evaluations were weakly linked to critical reasoning, but not to concept coverage and reception by others. In contrast, in the AI mode, self-evaluations were moderately linked to concept coverage and reception by others.
This suggests that different tools may influence which aspects of their understanding participants consider in self-evaluation, which warrants further investigation.


\myparagraph{Effects on Search Processes}
While we did not find evidence for differences between tool conditions in \textbf{time spent engaging with the tool} (H3a) and \textbf{time spent writing the assessment} (H3c), we did find differences in \textbf{links clicked}, with participants in the AI mode condition rarely clicking on any links, thus confirming H3b. 
These findings suggest that, despite the lack of epistemic signals provided in the AI mode condition, participants were not motivated to verify the information presented by the system. 
This aligns with other recent findings on how links in LLM outputs are rarely clicked, while nonetheless causing users to perceive the output to be trustworthy~\cite{kim_fostering_2025,chapekis_investigating_2026, ding2025citations}. 



\subsection{Implications}
In the following, we discuss what our findings and exploratory insights mean for searching for news with contemporary information access tools. We also outline implications for tool design and research efforts towards tools and interfaces that support a well-informed public.

 \myparagraph{Search efficiency.} Although in the AI mode condition participants spent on average the longest time interacting with information, this did \textit{not result in better search outcomes} (i.e., higher concept coverage and critical reasoning levels, more positive reception by others). These findings challenge claims by search engine providers that LLM-driven search modes increase search efficiency, at least for news searches.
 
 \myparagraph{Role of information access tools.} In the AI mode condition, 86\% of searches were zero-click searches, with participants not clicking any links to external sources.
 This behavior reflects strong reliance on the AI mode output, despite the sensitive news context, which is somewhat at odds with prior findings on how AI-use disclosure in journalism can negatively impact perceived trustworthiness~\cite{mattis_feeling_2026}.
 Yet, this observation is consistent with recent findings by~\citet{lichtenegger_comparative_2026} on how users approach AI mode search to \textit{delegate and consume} rather than \textit{browse and verify}. 
 Especially in the news context, this behavioral shift highlights a changing role of search engines: Rather than directing searchers to external sources, information is delivered directly to the user in a way that implies high credibility and discourages exploration of original news sources.
 In this scenario, LLM-driven search tools effectively take on the role of a journalist, curating and delivering news content directly to users. This shift from a diverse media landscape toward centralized user capture has severe impacts on societal information resilience~\cite{uusikyla_introduction_2024}, and should have major implications on the responsibility of LLM-driven search tool providers for ensuring a well-informed public.


\myparagraph{Recognizing responsibility} Interestingly, the logged system outputs suggest that there seems to be some recognition of the responsibility to support a well-informed public when it comes to news searches: in the advanced-features conditions, for which we used the \textsc{Google Search API} (SerpApi), participants were exposed to SERPs with considerably fewer AI overviews (7.6\% of searches) than observed for other factual information needs~\cite{mirandasantos_different_2026}, and a high proportion of top stories, featuring news articles prominently on the SERP (60\% of searches). 
This suggests that news-related SERPs might be intentionally designed to encourage engagement with news sources and avoid exposing users to potentially incorrect AI overviews.
However, in the AI mode, we did not observe comparable measures. The sense of responsibility for keeping the public well-informed, evident in advanced-feature SERPs, does not yet appear to be reflected in AI mode search interfaces, although there seem to be ongoing developments in this area~\cite{google_more_2026}.
More targeted research is needed to better understand how different information access tools and modes handle news-related information needs.
Importantly, decisions about when and how to recognize this responsibility should not be left to commercial search engine providers. Instead, we need transparency and public oversight, appropriate regulation, and, ideally, further efforts to develop alternative information access systems as public goods~\cite{OpenWebSearch}.


\myparagraph{Supporting a well-informed public}
Given the high societal relevance of news-related information, we argue that information access tools should refrain from offering information with little or no context. At a minimum, they should clearly indicate when and by whom information was produced, and potentially under what circumstances. Ideally, they would facilitate a broader understanding of available information, including an awareness of its uncertainty, and offer effective support for news-related searches. Although there are some encouraging research efforts toward that end~\cite{elsweiler_query_2025, subramanian_combining_2023, mattis_nudging_2025, vanderbles_effects_2020, elsweiler_tool_2026, bink_can_2026a}, further research is needed to identify practicable approaches and assess their long-term impact.


\subsection{Limitations and Future Work}
When designing the study, we prioritized high ecological validity by creating a scenario that closely reflects real-world search settings in which participants could freely access information
with the assigned tool. 
Doing so, we necessarily compromised on the level of experimental control over the information to which participants were exposed. Future research should consider more controlled information settings to isolate the influence of tool features on search outcomes.
We also restricted this study to a single search session, focusing on immediate search processes and outcomes. Future work should consider longitudinal designs, to investigate longterm information access tool differences, as well as potential effects arising from feedback loops of LLM-driven interactions with news-related information~\cite{wihbey_ai_2024}. 
Since we were interested in how information access tools affect search interactions and outcomes across different news topics, we did not account for the topical variations observed in our data in our a priori power analysis. Future studies should investigate these variations, and consider larger sample sizes to more reliably detect interaction effects between topic and tool on search processes and outcomes.

When designing this study, we found that established tools for measuring search outcomes, such as knowledge quizzes, are not well suited to the news context, where information is often uncertain and evolving, and experimental designs must be adaptable to rapidly changing topics.
We therefore focused on search outcomes such as concept coverage and critical reasoning, for which we collected written assessments. However, in a crowdsourcing setting with little control over participant behavior, the validity of such textual responses can be compromised.
To reduce this risk, we asked participants to report any use of external LLMs or search engines, assured them their reward would not be affected, and excluded these cases from analysis. 
Further, we initially wanted to measure \textit{uncertainty awareness} rather than \textit{uncertainty perception} (see Footnote~\ref{foot:uncertainty}). Yet, to do so, methods for assessing and quantifying topical uncertainty are needed. 
Future work should focus on developing and validating robust methods to assess news-related search outcomes.

\section{Conclusion} 
\label{sec:conclusion}
We investigated differences in how ten-blue-links, advanced features, and AI mode search shape search outcomes and processes when users search for news-related information. 
While we did not find cross-topic differences in search outcomes, exploratory insights suggest that topics, users' prior understanding, and effort devoted to the task may impact how different tools and interfaces shape search outcomes. 
Investigating search processes, we observed a high proportion of zero-click searches in the AI mode condition, indicating that participants tended to rely on the system’s generated output rather than verifying it. 
Observing this behavior in the context of news-related searches, we argue that search engines are bearing an increasingly direct responsibility for keeping the public well informed.
This underscores the importance of monitoring how major information access systems handle news and how that affects both short-term user interactions and long-term public debate. 
Our work also highlights the need for further research on tools and interfaces that promote responsible news engagement, uncertainty awareness, and societal information resilience.




\begin{acks}
We want to thank the anonymous reviewers and Johanne R. Trippas for their helpful comments and feedback.
This research was partially funded by the DFG, German Research Foundation (``EmergentIR: 548295069).
\end{acks}
\bibliographystyle{ACM-Reference-Format}
\bibliography{refs}


\begin{thebibliography}{72}


\ifx \showCODEN    \undefined \def \showCODEN     #1{\unskip}     \fi
\ifx \showISBNx    \undefined \def \showISBNx     #1{\unskip}     \fi
\ifx \showISBNxiii \undefined \def \showISBNxiii  #1{\unskip}     \fi
\ifx \showISSN     \undefined \def \showISSN      #1{\unskip}     \fi
\ifx \showLCCN     \undefined \def \showLCCN      #1{\unskip}     \fi
\ifx \shownote     \undefined \def \shownote      #1{#1}          \fi
\ifx \showarticletitle \undefined \def \showarticletitle #1{#1}   \fi
\ifx \showURL      \undefined \def \showURL       {\relax}        \fi
\providecommand\bibfield[2]{#2}
\providecommand\bibinfo[2]{#2}
\providecommand\natexlab[1]{#1}
\providecommand\showeprint[2][]{arXiv:#2}

\bibitem[_go(2025)]%
        {_google_aimode_2025}
 \bibinfo{year}{2025}\natexlab{}.
\newblock \bibinfo{title}{Expanding {{AI Overviews}} and Introducing {{AI Mode}}}.
\newblock \bibinfo{howpublished}{https://blog.google/products-and-platforms/products/search/ai-mode-search/}.
\newblock


\bibitem[_co(2025)]%
        {_copilot_2025}
 \bibinfo{year}{2025}\natexlab{}.
\newblock \bibinfo{title}{Introducing {{Copilot Search}} in {{Bing}}}.
\newblock \bibinfo{howpublished}{https://blogs.bing.com/search/April-2025/Introducing-Copilot-Search-in-Bing}.
\newblock


\bibitem[_du(2026)]%
        {_duckai_}
 \bibinfo{year}{2026}\natexlab{}.
\newblock \bibinfo{title}{Duck.Ai - {{DuckDuckGo Help Pages}}}.
\newblock \bibinfo{howpublished}{https://duckduckgo.com/duckduckgo-help-pages/duckai}.
\newblock


\bibitem[eur(2026a)]%
        {eurotopics_coalition_2026}
 \bibinfo{year}{2026}\natexlab{a}.
\newblock \bibinfo{title}{Europeans Launch New Defence Alliance}.
\newblock \bibinfo{howpublished}{https://www.eurotopics.net/en/360849/europeans-launch-new-defence-alliance}.
\newblock


\bibitem[eur(2026b)]%
        {eurotopics_hungary_2026}
 \bibinfo{year}{2026}\natexlab{b}.
\newblock \bibinfo{title}{Hungary: President Ousted by Amendment?}
\newblock \bibinfo{howpublished}{https://www.eurotopics.net/en/360781/hungary-president-ousted-by-amendment}.
\newblock


\bibitem[_ya(2026)]%
        {_yahooscout_}
 \bibinfo{year}{2026}\natexlab{}.
\newblock \bibinfo{title}{Introducing {{Yahoo Scout}}, a {{New AI Answer Engine}} \textbar{} {{Yahoo Inc}}.}
\newblock \bibinfo{howpublished}{https://www.yahooinc.com/press/introducing-yahoo-scout-a-new-ai-answer-engine}.
\newblock


\bibitem[_ju(2026)]%
        {_just_2026}
 \bibinfo{year}{2026}\natexlab{}.
\newblock \bibinfo{title}{Just Ask Anything: A Seamless New {{Search}} Experience}.
\newblock \bibinfo{howpublished}{https://blog.google/products-and-platforms/products/search/ai-mode-ai-overviews-updates/}.
\newblock


\bibitem[goo(2026)]%
        {google_more_2026}
 \bibinfo{year}{2026}\natexlab{}.
\newblock \bibinfo{title}{More Ways to Connect with the Web from {{Search}}}.
\newblock \bibinfo{howpublished}{https://blog.google/products-and-platforms/products/search/updates-ai-mode-overviews-explore-web/}.
\newblock


\bibitem[eur(2026c)]%
        {eurotopics_iran_2026}
 \bibinfo{year}{2026}\natexlab{c}.
\newblock \bibinfo{title}{New Strikes in {{Iran}} War: What Comes Next?}
\newblock \bibinfo{howpublished}{https://www.eurotopics.net/en/360701/new-strikes-in-iran-war-what-comes-next}.
\newblock


\bibitem[Ope(2026)]%
        {OpenWebSearch}
 \bibinfo{year}{2026}\natexlab{}.
\newblock \bibinfo{title}{Open Web Search Project}.
\newblock \bibinfo{howpublished}{https://openwebsearch.eu/welcome/}.
\newblock


\bibitem[Agarwal and Sen(2026)]%
        {agarwal_impact_2026}
\bibfield{author}{\bibinfo{person}{Saharsh Agarwal} {and} \bibinfo{person}{Ananya Sen}.} \bibinfo{year}{2026}\natexlab{}.
\newblock \bibinfo{title}{The {{Impact}} of {{Google AI Overviews}} on {{Publisher Traffic}} and {{User Experience}}: {{Evidence}} from a {{Field Experiment}}}.
\newblock
\showeprint[social science research network]{6513059}
\href{https://doi.org/10.2139/ssrn.6513059}{doi:\nolinkurl{10.2139/ssrn.6513059}}


\bibitem[Allawati et~al\mbox{.}(2026)]%
        {allawati_eye_2026}
\bibfield{author}{\bibinfo{person}{Sara Allawati}, \bibinfo{person}{Dana McKay}, \bibinfo{person}{Mark Sanderson}, \bibinfo{person}{Paul Thomas}, {and} \bibinfo{person}{Johanne Trippas}.} \bibinfo{year}{2026}\natexlab{}.
\newblock \showarticletitle{An {{Eye Tracking Study}}: {{Are AI Overviews Changing Search Behavior}}?}. In \bibinfo{booktitle}{\emph{Proceedings of the 49th {{International ACM SIGIR Conference}} on {{Research}} and {{Development}} in {{Information Retrieval}}}} \emph{(\bibinfo{series}{{{SIGIR}} '26})}. \bibinfo{publisher}{Association for Computing Machinery}, \bibinfo{address}{New York, NY, USA}, \bibinfo{pages}{29--40}.
\newblock
\showISBNx{979-8-4007-2599-9}
\href{https://doi.org/10.1145/3805712.3809530}{doi:\nolinkurl{10.1145/3805712.3809530}}


\bibitem[Arguello(2017)]%
        {arguello_aggregated_2017}
\bibfield{author}{\bibinfo{person}{Jaime Arguello}.} \bibinfo{year}{2017}\natexlab{}.
\newblock \showarticletitle{Aggregated {{Search}}}.
\newblock \bibinfo{journal}{\emph{Foundations and Trends in Information Retrieval}} \bibinfo{volume}{10}, \bibinfo{number}{5} (\bibinfo{date}{March} \bibinfo{year}{2017}), \bibinfo{pages}{365--502}.
\newblock
\showISSN{1554-0669}
\href{https://doi.org/10.1561/1500000052}{doi:\nolinkurl{10.1561/1500000052}}


\bibitem[Arguello et~al\mbox{.}(2012)]%
        {arguello_task_2012}
\bibfield{author}{\bibinfo{person}{Jaime Arguello}, \bibinfo{person}{Wan-Ching Wu}, \bibinfo{person}{Diane Kelly}, {and} \bibinfo{person}{Ashlee Edwards}.} \bibinfo{year}{2012}\natexlab{}.
\newblock \showarticletitle{Task Complexity, Vertical Display and User Interaction in Aggregated Search}. In \bibinfo{booktitle}{\emph{Proceedings of the 35th International {{ACM SIGIR}} Conference on {{Research}} and Development in Information Retrieval}} \emph{(\bibinfo{series}{{{SIGIR}} '12})}. \bibinfo{publisher}{Association for Computing Machinery}, \bibinfo{address}{New York, NY, USA}, \bibinfo{pages}{435--444}.
\newblock
\showISBNx{978-1-4503-1472-5}
\href{https://doi.org/10.1145/2348283.2348343}{doi:\nolinkurl{10.1145/2348283.2348343}}


\bibitem[Beets et~al\mbox{.}(2025)]%
        {beets_mixedmethods_2025}
\bibfield{author}{\bibinfo{person}{Becca Beets}, \bibinfo{person}{Dominique Brossard}, {and} \bibinfo{person}{Dietram~A. Scheufele}.} \bibinfo{year}{2025}\natexlab{}.
\newblock \showarticletitle{A {{Mixed-Methods Study}} of {{Public Understanding}} of {{Scientific Uncertainty}}}.
\newblock \bibinfo{journal}{\emph{Science Communication}} (\bibinfo{date}{June} \bibinfo{year}{2025}), \bibinfo{pages}{10755470251348142}.
\newblock
\showISSN{1075-5470}
\href{https://doi.org/10.1177/10755470251348142}{doi:\nolinkurl{10.1177/10755470251348142}}


\bibitem[Bentley et~al\mbox{.}(2019)]%
        {bentley_understanding_2019}
\bibfield{author}{\bibinfo{person}{Frank Bentley}, \bibinfo{person}{Katie Quehl}, \bibinfo{person}{Jordan {Wirfs-Brock}}, {and} \bibinfo{person}{Melissa Bica}.} \bibinfo{year}{2019}\natexlab{}.
\newblock \showarticletitle{Understanding {{Online News Behaviors}}}. In \bibinfo{booktitle}{\emph{Proceedings of the 2019 {{CHI Conference}} on {{Human Factors}} in {{Computing Systems}}}} \emph{(\bibinfo{series}{{{CHI}} '19})}. \bibinfo{publisher}{Association for Computing Machinery}, \bibinfo{address}{New York, NY, USA}, \bibinfo{pages}{1--11}.
\newblock
\showISBNx{978-1-4503-5970-2}
\href{https://doi.org/10.1145/3290605.3300820}{doi:\nolinkurl{10.1145/3290605.3300820}}


\bibitem[Bink et~al\mbox{.}(2026)]%
        {bink_can_2026a}
\bibfield{author}{\bibinfo{person}{Markus Bink}, \bibinfo{person}{Marten Risius}, \bibinfo{person}{David Elsweiler}, {and} \bibinfo{person}{Udo Kruschwitz}.} \bibinfo{year}{2026}\natexlab{}.
\newblock \showarticletitle{"{{Can You Tell Me}}?": {{Designing Copilots}} to {{Support Human Judgement}} in {{Online Information Seeking}}}. In \bibinfo{booktitle}{\emph{Proceedings of the 2026 {{Conference}} on {{Human Information Interaction}} and {{Retrieval}}}} \emph{(\bibinfo{series}{{{CHIIR}} '26})}. \bibinfo{publisher}{Association for Computing Machinery}, \bibinfo{address}{New York, NY, USA}, \bibinfo{pages}{172--182}.
\newblock
\showISBNx{979-8-4007-2414-5}
\href{https://doi.org/10.1145/3786304.3787866}{doi:\nolinkurl{10.1145/3786304.3787866}}


\bibitem[Bink et~al\mbox{.}(2022)]%
        {bink_featured_2022}
\bibfield{author}{\bibinfo{person}{Markus Bink}, \bibinfo{person}{Steven Zimmerman}, {and} \bibinfo{person}{David Elsweiler}.} \bibinfo{year}{2022}\natexlab{}.
\newblock \showarticletitle{Featured {{Snippets}} and Their {{Influence}} on {{Users}}' {{Credibility Judgements}}}. In \bibinfo{booktitle}{\emph{Proceedings of the 2022 {{Conference}} on {{Human Information Interaction}} and {{Retrieval}}}} \emph{(\bibinfo{series}{{{CHIIR}} '22})}. \bibinfo{publisher}{Association for Computing Machinery}, \bibinfo{address}{New York, NY, USA}, \bibinfo{pages}{113--122}.
\newblock
\showISBNx{978-1-4503-9186-3}
\href{https://doi.org/10.1145/3498366.3505766}{doi:\nolinkurl{10.1145/3498366.3505766}}


\bibitem[Capra and Arguello(2023)]%
        {capra_how_2023}
\bibfield{author}{\bibinfo{person}{Robert Capra} {and} \bibinfo{person}{Jaime Arguello}.} \bibinfo{year}{2023}\natexlab{}.
\newblock \bibinfo{title}{How Does {{AI}} Chat Change Search Behaviors?}
\newblock
\showeprint[arxiv]{2307.03826}~[cs.HC]
\href{https://doi.org/10.48550/arXiv.2307.03826}{doi:\nolinkurl{10.48550/arXiv.2307.03826}}


\bibitem[Chapekis et~al\mbox{.}(2026)]%
        {chapekis_investigating_2026}
\bibfield{author}{\bibinfo{person}{Athena Chapekis}, \bibinfo{person}{Anna Lieb}, \bibinfo{person}{Sono Shah}, {and} \bibinfo{person}{Aaron Smith}.} \bibinfo{year}{2026}\natexlab{}.
\newblock \bibinfo{title}{Investigating {{Click Behaviors On Google Search Result Pages That Produce}} an {{AI Overview}}}.
\newblock
\showeprint[arxiv]{2608.04831}~[cs.HC]
\href{https://doi.org/10.48550/arXiv.2608.04831}{doi:\nolinkurl{10.48550/arXiv.2608.04831}}


\bibitem[Chatterji et~al\mbox{.}(2025)]%
        {chatterji_how_2025}
\bibfield{author}{\bibinfo{person}{Aaron Chatterji}, \bibinfo{person}{Thomas Cunningham}, \bibinfo{person}{David~J. Deming}, \bibinfo{person}{Zoe Hitzig}, \bibinfo{person}{Christopher Ong}, \bibinfo{person}{Carl~Yan Shan}, {and} \bibinfo{person}{Kevin Wadman}.} \bibinfo{year}{2025}\natexlab{}.
\newblock \bibinfo{title}{How {{People Use ChatGPT}}}.
\newblock
\showeprint[national bureau of economic research]{34255}
\href{https://doi.org/10.3386/w34255}{doi:\nolinkurl{10.3386/w34255}}


\bibitem[Cruz(2026)]%
        {cruz_illusions_2026}
\bibfield{author}{\bibinfo{person}{Nicole Cruz}.} \bibinfo{year}{2026}\natexlab{}.
\newblock \showarticletitle{Illusions of {{Understanding}} from {{Outsourcing Thinking}} to {{LLMs}}}.
\newblock \bibinfo{journal}{\emph{Computational Brain \& Behavior}} (\bibinfo{date}{April} \bibinfo{year}{2026}).
\newblock
\showISSN{2522-087X}
\href{https://doi.org/10.1007/s42113-026-00288-6}{doi:\nolinkurl{10.1007/s42113-026-00288-6}}


\bibitem[Delikoura et~al\mbox{.}(2025)]%
        {delikoura_superficial_2025}
\bibfield{author}{\bibinfo{person}{Iris Delikoura}, \bibinfo{person}{Yi~R. Fung}, {and} \bibinfo{person}{Pan Hui}.} \bibinfo{year}{2025}\natexlab{}.
\newblock \bibinfo{title}{From {{Superficial Outputs}} to {{Superficial Learning}}: {{Risks}} of {{Large Language Models}} in {{Education}}}.
\newblock
\showeprint[arxiv]{2509.21972}~[cs.CY]
\href{https://doi.org/10.48550/arXiv.2509.21972}{doi:\nolinkurl{10.48550/arXiv.2509.21972}}


\bibitem[Ding et~al\mbox{.}(2025)]%
        {ding2025citations}
\bibfield{author}{\bibinfo{person}{Yifan Ding}, \bibinfo{person}{Matthew Facciani}, \bibinfo{person}{Ellen Joyce}, \bibinfo{person}{Amrit Poudel}, \bibinfo{person}{Sanmitra Bhattacharya}, \bibinfo{person}{Balaji Veeramani}, \bibinfo{person}{Sal Aguinaga}, {and} \bibinfo{person}{Tim Weninger}.} \bibinfo{year}{2025}\natexlab{}.
\newblock \showarticletitle{Citations and trust in llm generated responses}. In \bibinfo{booktitle}{\emph{Proceedings of the AAAI conference on artificial intelligence}}, Vol.~\bibinfo{volume}{39}. \bibinfo{pages}{23787--23795}.
\newblock


\bibitem[Elsweiler(2026)]%
        {elsweiler_tool_2026}
\bibfield{author}{\bibinfo{person}{David Elsweiler}.} \bibinfo{year}{2026}\natexlab{}.
\newblock \showarticletitle{From {{Tool}} to {{Teacher}}: {{Rethinking Search Systems}} as {{Instructive Interfaces}}}. In \bibinfo{booktitle}{\emph{Proceedings of the 2026 {{Conference}} on {{Human Information Interaction}} and {{Retrieval}}}} \emph{(\bibinfo{series}{{{CHIIR}} '26})}. \bibinfo{publisher}{Association for Computing Machinery}, \bibinfo{address}{New York, NY, USA}, \bibinfo{pages}{17--27}.
\newblock
\showISBNx{979-8-4007-2414-5}
\href{https://doi.org/10.1145/3786304.3787945}{doi:\nolinkurl{10.1145/3786304.3787945}}


\bibitem[Elsweiler et~al\mbox{.}(2025)]%
        {elsweiler_query_2025}
\bibfield{author}{\bibinfo{person}{David Elsweiler}, \bibinfo{person}{Samy Ateia}, \bibinfo{person}{Markus Bink}, \bibinfo{person}{Gregor Donabauer}, \bibinfo{person}{Marcos Fern{\'a}ndez~Pichel}, \bibinfo{person}{Alexander Frummet}, \bibinfo{person}{Udo Kruschwitz}, \bibinfo{person}{David~E. Losada}, \bibinfo{person}{Bernd Ludwig}, \bibinfo{person}{Selina Meyer}, {and} \bibinfo{person}{Noel Pascual~Presa}.} \bibinfo{year}{2025}\natexlab{}.
\newblock \showarticletitle{Query {{Smarter}}, {{Trust Better}}? {{Exploring Search Behaviours}} for {{Verifying News Accuracy}}}. In \bibinfo{booktitle}{\emph{Proceedings of the 48th {{International ACM SIGIR Conference}} on {{Research}} and {{Development}} in {{Information Retrieval}}}} \emph{(\bibinfo{series}{{{SIGIR}} '25})}. \bibinfo{publisher}{Association for Computing Machinery}, \bibinfo{address}{New York, NY, USA}, \bibinfo{pages}{515--526}.
\newblock
\showISBNx{979-8-4007-1592-1}
\href{https://doi.org/10.1145/3726302.3730067}{doi:\nolinkurl{10.1145/3726302.3730067}}


\bibitem[Faul et~al\mbox{.}(2009)]%
        {faul2009statistical}
\bibfield{author}{\bibinfo{person}{Franz Faul}, \bibinfo{person}{Edgar Erdfelder}, \bibinfo{person}{Axel Buchner}, {and} \bibinfo{person}{Albert-Georg Lang}.} \bibinfo{year}{2009}\natexlab{}.
\newblock \showarticletitle{Statistical power analyses using G* Power 3.1: Tests for correlation and regression analyses}.
\newblock \bibinfo{journal}{\emph{Behavior research methods}} \bibinfo{volume}{41}, \bibinfo{number}{4} (\bibinfo{year}{2009}), \bibinfo{pages}{1149--1160}.
\newblock


\bibitem[Fletcher and Verckist(2025)]%
        {fletcher2025news}
\bibfield{author}{\bibinfo{person}{J Fletcher} {and} \bibinfo{person}{D Verckist}.} \bibinfo{year}{2025}\natexlab{}.
\newblock \bibinfo{title}{News Integrity in AI Assistants: An international PSM study}.
\newblock


\bibitem[Fubel et~al\mbox{.}(2023)]%
        {fubel_rankings_2023}
\bibfield{author}{\bibinfo{person}{Erik Fubel}, \bibinfo{person}{Niclas~Michael Groll}, \bibinfo{person}{Patrick Gundlach}, \bibinfo{person}{Qiwei Han}, {and} \bibinfo{person}{Maximilian Kaiser}.} \bibinfo{year}{2023}\natexlab{}.
\newblock \bibinfo{title}{Beyond {{Rankings}}: {{Exploring}} the {{Impact}} of {{SERP Features}} on {{Organic Click-through Rates}}}.
\newblock
\showeprint[arxiv]{2306.01785}~[cs.IR]
\href{https://doi.org/10.48550/arXiv.2306.01785}{doi:\nolinkurl{10.48550/arXiv.2306.01785}}


\bibitem[Gleason et~al\mbox{.}(2023)]%
        {gleason_google_2023}
\bibfield{author}{\bibinfo{person}{Jeffrey Gleason}, \bibinfo{person}{Desheng Hu}, \bibinfo{person}{Ronald~E. Robertson}, {and} \bibinfo{person}{Christo Wilson}.} \bibinfo{year}{2023}\natexlab{}.
\newblock \showarticletitle{Google the {{Gatekeeper}}: {{How Search Components Affect Clicks}} and {{Attention}}}.
\newblock \bibinfo{journal}{\emph{Proceedings of the International AAAI Conference on Web and Social Media}}  \bibinfo{volume}{17} (\bibinfo{date}{June} \bibinfo{year}{2023}), \bibinfo{pages}{245--256}.
\newblock
\showISSN{2334-0770}
\href{https://doi.org/10.1609/icwsm.v17i1.22142}{doi:\nolinkurl{10.1609/icwsm.v17i1.22142}}


\bibitem[Haider and Sundin(2019)]%
        {haider_invisible_2019}
\bibfield{author}{\bibinfo{person}{Jutta Haider} {and} \bibinfo{person}{Olof Sundin}.} \bibinfo{year}{2019}\natexlab{}.
\newblock \bibinfo{booktitle}{\emph{Invisible {{Search}} and {{Online Search Engines}}: {{The Ubiquity}} of {{Search}} in {{Everyday Life}}}}.
\newblock \bibinfo{publisher}{Routledge}, \bibinfo{address}{London}.
\newblock
\showISBNx{978-0-429-44854-6}
\href{https://doi.org/10.4324/9780429448546}{doi:\nolinkurl{10.4324/9780429448546}}


\bibitem[Holm(1979)]%
        {holm_simple_1979}
\bibfield{author}{\bibinfo{person}{Sture Holm}.} \bibinfo{year}{1979}\natexlab{}.
\newblock \showarticletitle{A {{Simple Sequentially Rejective Multiple Test Procedure}}}.
\newblock \bibinfo{journal}{\emph{Scandinavian Journal of Statistics}} \bibinfo{volume}{6}, \bibinfo{number}{2} (\bibinfo{year}{1979}), \bibinfo{pages}{65--70}.
\newblock
\showISSN{0303-6898}
\showeprint[jstor]{4615733}


\bibitem[Khosravi and Yoganarasimhan(2026)]%
        {khosravi_impact_2026}
\bibfield{author}{\bibinfo{person}{Mehrzad Khosravi} {and} \bibinfo{person}{Hema Yoganarasimhan}.} \bibinfo{year}{2026}\natexlab{}.
\newblock \bibinfo{title}{Impact of {{AI Search Summaries}} on {{Website Traffic}}: {{Evidence}} from {{Google AI Overviews}} and {{Wikipedia}}}.
\newblock
\showeprint[social science research network]{6164926}
\href{https://doi.org/10.2139/ssrn.6164926}{doi:\nolinkurl{10.2139/ssrn.6164926}}


\bibitem[Kim et~al\mbox{.}(2025)]%
        {kim_fostering_2025}
\bibfield{author}{\bibinfo{person}{Sunnie S.~Y. Kim}, \bibinfo{person}{Jennifer~Wortman Vaughan}, \bibinfo{person}{Q.~Vera Liao}, \bibinfo{person}{Tania Lombrozo}, {and} \bibinfo{person}{Olga Russakovsky}.} \bibinfo{year}{2025}\natexlab{}.
\newblock \showarticletitle{Fostering {{Appropriate Reliance}} on {{Large Language Models}}: {{The Role}} of {{Explanations}}, {{Sources}}, and {{Inconsistencies}}}. In \bibinfo{booktitle}{\emph{Proceedings of the 2025 {{CHI Conference}} on {{Human Factors}} in {{Computing Systems}}}} \emph{(\bibinfo{series}{{{CHI}} '25})}. \bibinfo{publisher}{Association for Computing Machinery}, \bibinfo{address}{New York, NY, USA}, \bibinfo{pages}{1--19}.
\newblock
\showISBNx{979-8-4007-1394-1}
\href{https://doi.org/10.1145/3706598.3714020}{doi:\nolinkurl{10.1145/3706598.3714020}}


\bibitem[Kim et~al\mbox{.}(2026)]%
        {kim_algorithm_2026}
\bibfield{author}{\bibinfo{person}{Tae~Woo Kim}, \bibinfo{person}{Umair Usman}, \bibinfo{person}{Aaron Garvey}, {and} \bibinfo{person}{Adam Duhachek}.} \bibinfo{year}{2026}\natexlab{}.
\newblock \showarticletitle{From Algorithm Aversion to {{AI}} Dependence: {{Deskilling}}, Upskilling, and Emerging Addictions in the {{GenAI}} Age}.
\newblock \bibinfo{journal}{\emph{Consumer Psychology Review}} \bibinfo{volume}{9}, \bibinfo{number}{1} (\bibinfo{year}{2026}), \bibinfo{pages}{142--164}.
\newblock
\showISSN{2476-1281}
\href{https://doi.org/10.1002/arcp.70008}{doi:\nolinkurl{10.1002/arcp.70008}}


\bibitem[Kirsten et~al\mbox{.}(2025)]%
        {kirsten_characterizing_2025}
\bibfield{author}{\bibinfo{person}{Elisabeth Kirsten}, \bibinfo{person}{Jost~Grosse Perdekamp}, \bibinfo{person}{Mihir Upadhyay}, \bibinfo{person}{Krishna~P. Gummadi}, {and} \bibinfo{person}{Muhammad~Bilal Zafar}.} \bibinfo{year}{2025}\natexlab{}.
\newblock \bibinfo{title}{Characterizing {{Web Search}} in {{The Age}} of {{Generative AI}}}.
\newblock \bibinfo{howpublished}{https://arxiv.org/abs/2510.11560v1}.
\newblock


\bibitem[Kleis~Nielsen and Ganter(2018)]%
        {kleisnielsen_dealing_2018}
\bibfield{author}{\bibinfo{person}{Rasmus Kleis~Nielsen} {and} \bibinfo{person}{Sarah~Anne Ganter}.} \bibinfo{year}{2018}\natexlab{}.
\newblock \showarticletitle{Dealing with Digital Intermediaries: {{A}} Case Study of the Relations between Publishers and Platforms}.
\newblock \bibinfo{journal}{\emph{New Media \& Society}} \bibinfo{volume}{20}, \bibinfo{number}{4} (\bibinfo{date}{April} \bibinfo{year}{2018}), \bibinfo{pages}{1600--1617}.
\newblock
\showISSN{1461-4448}
\href{https://doi.org/10.1177/1461444817701318}{doi:\nolinkurl{10.1177/1461444817701318}}


\bibitem[Lam et~al\mbox{.}(2024)]%
        {lam_concept_2024}
\bibfield{author}{\bibinfo{person}{Michelle~S. Lam}, \bibinfo{person}{Janice Teoh}, \bibinfo{person}{James~A. Landay}, \bibinfo{person}{Jeffrey Heer}, {and} \bibinfo{person}{Michael~S. Bernstein}.} \bibinfo{year}{2024}\natexlab{}.
\newblock \showarticletitle{Concept {{Induction}}: {{Analyzing Unstructured Text}} with {{High-Level Concepts Using LLooM}}}. In \bibinfo{booktitle}{\emph{Proceedings of the 2024 {{CHI Conference}} on {{Human Factors}} in {{Computing Systems}}}} \emph{(\bibinfo{series}{{{CHI}} '24})}. \bibinfo{publisher}{Association for Computing Machinery}, \bibinfo{address}{New York, NY, USA}, \bibinfo{pages}{1--28}.
\newblock
\showISBNx{979-8-4007-0330-0}
\href{https://doi.org/10.1145/3613904.3642830}{doi:\nolinkurl{10.1145/3613904.3642830}}


\bibitem[Lichtenegger et~al\mbox{.}(2026)]%
        {lichtenegger_comparative_2026}
\bibfield{author}{\bibinfo{person}{Elsa Lichtenegger}, \bibinfo{person}{Aleksandra Urman}, {and} \bibinfo{person}{Aniko Hannak}.} \bibinfo{year}{2026}\natexlab{}.
\newblock \showarticletitle{A {{Comparative Study}} of {{Users}}' {{Information-Seeking Practices Across Search Engines}} and {{Generative AI Chatbots}}}. In \bibinfo{booktitle}{\emph{Proceedings of the 49th {{International ACM SIGIR Conference}} on {{Research}} and {{Development}} in {{Information Retrieval}}}} \emph{(\bibinfo{series}{{{SIGIR}} '26})}. \bibinfo{publisher}{Association for Computing Machinery}, \bibinfo{address}{New York, NY, USA}, \bibinfo{pages}{1094--1105}.
\newblock
\showISBNx{979-8-4007-2599-9}
\href{https://doi.org/10.1145/3805712.3809525}{doi:\nolinkurl{10.1145/3805712.3809525}}


\bibitem[Mattis et~al\mbox{.}(2025)]%
        {mattis_nudging_2025}
\bibfield{author}{\bibinfo{person}{Nicolas Mattis}, \bibinfo{person}{Tim Groot~Kormelink}, \bibinfo{person}{Philipp~K. Masur}, \bibinfo{person}{Judith Moeller}, {and} \bibinfo{person}{Wouter {van Atteveldt}}.} \bibinfo{year}{2025}\natexlab{}.
\newblock \showarticletitle{Nudging {{News Readers}}: {{A Mixed-Methods Approach}} to {{Understanding When}} and {{How Interface Nudges Affect News Selection}}}.
\newblock \bibinfo{journal}{\emph{Digital Journalism}} \bibinfo{volume}{13}, \bibinfo{number}{9} (\bibinfo{date}{Oct.} \bibinfo{year}{2025}), \bibinfo{pages}{1647--1667}.
\newblock
\showISSN{2167-0811}
\href{https://doi.org/10.1080/21670811.2024.2350464}{doi:\nolinkurl{10.1080/21670811.2024.2350464}}


\bibitem[Mattis et~al\mbox{.}(2026)]%
        {mattis_feeling_2026}
\bibfield{author}{\bibinfo{person}{Nicolas Mattis}, \bibinfo{person}{Kimon Kieslich}, {and} \bibinfo{person}{Claes {Holger de Vreese}}.} \bibinfo{year}{2026}\natexlab{}.
\newblock \showarticletitle{Feeling {{Iffy About Generative AI}}: {{Investigating Audiences}}' {{Trustworthiness Perceptions}} of {{Task-Specific AI Disclosures}}}.
\newblock \bibinfo{journal}{\emph{Digital Journalism}} \bibinfo{volume}{0}, \bibinfo{number}{0} (\bibinfo{date}{July} \bibinfo{year}{2026}), \bibinfo{pages}{1--21}.
\newblock
\showISSN{2167-0811}
\href{https://doi.org/10.1080/21670811.2026.2703599}{doi:\nolinkurl{10.1080/21670811.2026.2703599}}


\bibitem[Mayerhofer et~al\mbox{.}(2025)]%
        {mayerhofer_blending_2025}
\bibfield{author}{\bibinfo{person}{Kerstin Mayerhofer}, \bibinfo{person}{Rob Capra}, {and} \bibinfo{person}{David Elsweiler}.} \bibinfo{year}{2025}\natexlab{}.
\newblock \showarticletitle{Blending {{Queries}} and {{Conversations}}: {{Understanding Trust}}, {{Verification}}, and {{System Choice}} in {{Search}} and {{Chat Interactions}}}. In \bibinfo{booktitle}{\emph{Proceedings of the 2025 {{ACM SIGIR Conference}} on {{Human Information Interaction}} and {{Retrieval}}}} \emph{(\bibinfo{series}{{{CHIIR}} '25})}. \bibinfo{publisher}{Association for Computing Machinery}, \bibinfo{address}{New York, NY, USA}, \bibinfo{pages}{168--178}.
\newblock
\showISBNx{979-8-4007-1290-6}
\href{https://doi.org/10.1145/3698204.3716454}{doi:\nolinkurl{10.1145/3698204.3716454}}


\bibitem[Maynard(2026)]%
        {maynard2026aicognitivetrojanhorse}
\bibfield{author}{\bibinfo{person}{Andrew~D. Maynard}.} \bibinfo{year}{2026}\natexlab{}.
\newblock \bibinfo{title}{The AI Cognitive Trojan Horse: How Large Language Models May Bypass Human Epistemic Vigilance}.
\newblock
\showeprint[arxiv]{2601.07085}~[cs.HC]
\urldef\tempurl%
\url{https://arxiv.org/abs/2601.07085}
\showURL{%
\tempurl}


\bibitem[Melumad and Yun(2025)]%
        {melumad_experimental_2025}
\bibfield{author}{\bibinfo{person}{Shiri Melumad} {and} \bibinfo{person}{Jin~Ho Yun}.} \bibinfo{year}{2025}\natexlab{}.
\newblock \showarticletitle{Experimental Evidence of the Effects of Large Language Models versus Web Search on Depth of Learning}.
\newblock \bibinfo{journal}{\emph{PNAS Nexus}} \bibinfo{volume}{4}, \bibinfo{number}{10} (\bibinfo{date}{Oct.} \bibinfo{year}{2025}), \bibinfo{pages}{pgaf316}.
\newblock
\showISSN{2752-6542}
\href{https://doi.org/10.1093/pnasnexus/pgaf316}{doi:\nolinkurl{10.1093/pnasnexus/pgaf316}}


\bibitem[Messeri and Crockett(2024)]%
        {messeri_artificial_2024}
\bibfield{author}{\bibinfo{person}{Lisa Messeri} {and} \bibinfo{person}{M.~J. Crockett}.} \bibinfo{year}{2024}\natexlab{}.
\newblock \showarticletitle{Artificial Intelligence and Illusions of Understanding in Scientific Research}.
\newblock \bibinfo{journal}{\emph{Nature}} \bibinfo{volume}{627}, \bibinfo{number}{8002} (\bibinfo{date}{March} \bibinfo{year}{2024}), \bibinfo{pages}{49--58}.
\newblock
\showISSN{1476-4687}
\href{https://doi.org/10.1038/s41586-024-07146-0}{doi:\nolinkurl{10.1038/s41586-024-07146-0}}


\bibitem[Minici et~al\mbox{.}(2025)]%
        {minici_auditing_2025}
\bibfield{author}{\bibinfo{person}{Marco Minici}, \bibinfo{person}{Cristian Consonni}, \bibinfo{person}{Federico Cinus}, {and} \bibinfo{person}{Giuseppe Manco}.} \bibinfo{year}{2025}\natexlab{}.
\newblock \bibinfo{title}{Auditing {{LLM Editorial Bias}} in {{News Media Exposure}}}.
\newblock
\showeprint[arxiv]{2510.27489}~[cs]
\href{https://doi.org/10.48550/arXiv.2510.27489}{doi:\nolinkurl{10.48550/arXiv.2510.27489}}


\bibitem[Miranda~Santos and Teixeira~Lopes(2026a)]%
        {mirandasantos_different_2026}
\bibfield{author}{\bibinfo{person}{Adelaide Miranda~Santos} {and} \bibinfo{person}{Carla Teixeira~Lopes}.} \bibinfo{year}{2026}\natexlab{a}.
\newblock \showarticletitle{Different {{Intents}}, {{Different Result Pages}}: {{A Study}} of~{{Search Engine Results Pages Composition}}}. In \bibinfo{booktitle}{\emph{Research {{Challenges}} in {{Information Science}}}}, \bibfield{editor}{\bibinfo{person}{Thomas Polacsek}, \bibinfo{person}{Marcela Ruiz}, \bibinfo{person}{Jolita Ralyt{\'e}}, {and} \bibinfo{person}{Franck Ravat}} (Eds.). \bibinfo{publisher}{Springer Nature Switzerland}, \bibinfo{address}{Cham}, \bibinfo{pages}{439--455}.
\newblock
\showISBNx{978-3-032-26836-5}
\href{https://doi.org/10.1007/978-3-032-26836-5_27}{doi:\nolinkurl{10.1007/978-3-032-26836-5_27}}


\bibitem[Miranda~Santos and Teixeira~Lopes(2026b)]%
        {mirandasantos_taxonomy_2026}
\bibfield{author}{\bibinfo{person}{Adelaide Miranda~Santos} {and} \bibinfo{person}{Carla Teixeira~Lopes}.} \bibinfo{year}{2026}\natexlab{b}.
\newblock \showarticletitle{A {{Taxonomy}} and {{Catalog}} of {{SERP Elements Across Web Search Engines}}}. In \bibinfo{booktitle}{\emph{Proceedings of the 49th {{International ACM SIGIR Conference}} on {{Research}} and {{Development}} in {{Information Retrieval}}}} \emph{(\bibinfo{series}{{{SIGIR}} '26})}. \bibinfo{publisher}{Association for Computing Machinery}, \bibinfo{address}{New York, NY, USA}, \bibinfo{pages}{3328--3334}.
\newblock
\showISBNx{979-8-4007-2599-9}
\href{https://doi.org/10.1145/3805712.3808623}{doi:\nolinkurl{10.1145/3805712.3808623}}


\bibitem[Molerov et~al\mbox{.}(2026)]%
        {molerov_relationship_2026}
\bibfield{author}{\bibinfo{person}{Dimitri Molerov}, \bibinfo{person}{Denis Federiakin}, \bibinfo{person}{Olga {Zlatkin-Troitschanskaia}}, \bibinfo{person}{Kevin Shenavai}, \bibinfo{person}{Lukas Trierweiler}, {and} \bibinfo{person}{Marie-Theres Nagel}.} \bibinfo{year}{2026}\natexlab{}.
\newblock \showarticletitle{The Relationship between {{AI-chatbots}} Use, Student Assessment Performance and Learning Outcomes in Higher Education}.
\newblock \bibinfo{journal}{\emph{Unterrichtswissenschaft}} (\bibinfo{date}{Feb.} \bibinfo{year}{2026}).
\newblock
\showISSN{2520-873X}
\href{https://doi.org/10.1007/s42010-026-00242-2}{doi:\nolinkurl{10.1007/s42010-026-00242-2}}


\bibitem[Ng and Wessel(2026)]%
        {ng_ai_2026}
\bibfield{author}{\bibinfo{person}{Robin Ng} {and} \bibinfo{person}{Michael Wessel}.} \bibinfo{year}{2026}\natexlab{}.
\newblock \bibinfo{booktitle}{\emph{AI Overview or Overreach? Google’s Strategic Deployment of Generative AI in Search}}.
\newblock \bibinfo{type}{{T}echnical {R}eport}.
\newblock


\bibitem[Nielsen and Fletcher(2022)]%
        {nielsen_concentration_2022}
\bibfield{author}{\bibinfo{person}{R.~K. Nielsen} {and} \bibinfo{person}{R. Fletcher}.} \bibinfo{year}{2022}\natexlab{}.
\newblock \showarticletitle{Concentration of Online News Traffic and Publishers' Reliance on Platform Referrals: {{Evidence}} from Passive Tracking Data in the {{UK}}}.
\newblock \bibinfo{journal}{\emph{Journal of Quantitative Description: Digital Media}}  \bibinfo{volume}{2} (\bibinfo{year}{2022}).
\newblock


\bibitem[Oliveira and Teixeira~Lopes(2023)]%
        {oliveira_evolution_2023}
\bibfield{author}{\bibinfo{person}{Bruno Oliveira} {and} \bibinfo{person}{Carla Teixeira~Lopes}.} \bibinfo{year}{2023}\natexlab{}.
\newblock \showarticletitle{The {{Evolution}} of {{Web Search User Interfaces}} - {{An Archaeological Analysis}} of {{Google Search Engine Result Pages}}}. In \bibinfo{booktitle}{\emph{Proceedings of the 2023 {{Conference}} on {{Human Information Interaction}} and {{Retrieval}}}} \emph{(\bibinfo{series}{{{CHIIR}} '23})}. \bibinfo{publisher}{Association for Computing Machinery}, \bibinfo{address}{New York, NY, USA}, \bibinfo{pages}{55--68}.
\newblock
\showISBNx{979-8-4007-0035-4}
\href{https://doi.org/10.1145/3576840.3578320}{doi:\nolinkurl{10.1145/3576840.3578320}}


\bibitem[Pathiyan~Cherumanal et~al\mbox{.}(2024)]%
        {pathiyancherumanal_walert_2024}
\bibfield{author}{\bibinfo{person}{Sachin Pathiyan~Cherumanal}, \bibinfo{person}{Lin Tian}, \bibinfo{person}{Futoon~M. Abushaqra}, \bibinfo{person}{Angel~Felipe {Magnoss{\~a}o de Paula}}, \bibinfo{person}{Kaixin Ji}, \bibinfo{person}{Halil Ali}, \bibinfo{person}{Danula Hettiachchi}, \bibinfo{person}{Johanne~R. Trippas}, \bibinfo{person}{Falk Scholer}, {and} \bibinfo{person}{Damiano Spina}.} \bibinfo{year}{2024}\natexlab{}.
\newblock \showarticletitle{Walert: {{Putting Conversational Information Seeking Knowledge}} into {{Action}} by {{Building}} and {{Evaluating}} a {{Large Language Model-Powered Chatbot}}}. In \bibinfo{booktitle}{\emph{Proceedings of the 2024 {{Conference}} on {{Human Information Interaction}} and {{Retrieval}}}} \emph{(\bibinfo{series}{{{CHIIR}} '24})}. \bibinfo{publisher}{Association for Computing Machinery}, \bibinfo{address}{New York, NY, USA}, \bibinfo{pages}{401--405}.
\newblock
\showISBNx{979-8-4007-0434-5}
\href{https://doi.org/10.1145/3627508.3638309}{doi:\nolinkurl{10.1145/3627508.3638309}}


\bibitem[Rieger et~al\mbox{.}(2024)]%
        {rieger_responsible_2024}
\bibfield{author}{\bibinfo{person}{Alisa Rieger}, \bibinfo{person}{Tim Draws}, \bibinfo{person}{Nicolas Mattis}, \bibinfo{person}{David Maxwell}, \bibinfo{person}{David Elsweiler}, \bibinfo{person}{Ujwal Gadiraju}, \bibinfo{person}{Dana McKay}, \bibinfo{person}{Alessandro Bozzon}, {and} \bibinfo{person}{Maria~Soledad Pera}.} \bibinfo{year}{2024}\natexlab{}.
\newblock \showarticletitle{Responsible {{Opinion Formation}} on~{{Debated Topics}} in~{{Web Search}}}.
\newblock \bibinfo{journal}{\emph{Advances in Information Retrieval - 46th European Conference on Information Retrieval, ECIR 2024, Proceedings}} (\bibinfo{year}{2024}), \bibinfo{pages}{437--465}.
\newblock
\showISSN{978-3-031-56066-8}
\href{https://doi.org/10.1007/978-3-031-56066-8_32}{doi:\nolinkurl{10.1007/978-3-031-56066-8_32}}


\bibitem[Rieger et~al\mbox{.}(2026)]%
        {rieger_infuse_2026}
\bibfield{author}{\bibinfo{person}{Alisa Rieger}, \bibinfo{person}{Ran Yu}, \bibinfo{person}{Amir~Ebrahimi Fard}, \bibinfo{person}{Nicolas Mattis}, {and} \bibinfo{person}{Johanne~R. Trippas}.} \bibinfo{year}{2026}\natexlab{}.
\newblock \showarticletitle{{{INFUSE Workshop}}: {{The First Workshop}} on~{{INFormation Access}} in~{{Uncertainty ScEnarios}}}. In \bibinfo{booktitle}{\emph{Advances in {{Information Retrieval}}}}, \bibfield{editor}{\bibinfo{person}{Ricardo Campos}, \bibinfo{person}{Adam Jatowt}, \bibinfo{person}{Yanyan Lan}, \bibinfo{person}{Mohammad Aliannejadi}, \bibinfo{person}{Christine Bauer}, \bibinfo{person}{Sean MacAvaney}, \bibinfo{person}{Avishek Anand}, \bibinfo{person}{Zhaochun Ren}, \bibinfo{person}{Suzan Verberne}, \bibinfo{person}{Nan Bai}, {and} \bibinfo{person}{Masoud Mansoury}} (Eds.). \bibinfo{publisher}{Springer Nature Switzerland}, \bibinfo{address}{Cham}, \bibinfo{pages}{213--222}.
\newblock
\showISBNx{978-3-032-21324-2}
\href{https://doi.org/10.1007/978-3-032-21324-2_18}{doi:\nolinkurl{10.1007/978-3-032-21324-2_18}}


\bibitem[Risko and Gilbert(2016)]%
        {risko_cognitive_2016}
\bibfield{author}{\bibinfo{person}{Evan~F. Risko} {and} \bibinfo{person}{Sam~J. Gilbert}.} \bibinfo{year}{2016}\natexlab{}.
\newblock \showarticletitle{Cognitive {{Offloading}}}.
\newblock \bibinfo{journal}{\emph{Trends in Cognitive Sciences}} \bibinfo{volume}{20}, \bibinfo{number}{9} (\bibinfo{date}{Sept.} \bibinfo{year}{2016}), \bibinfo{pages}{676--688}.
\newblock
\showISSN{1364-6613, 1879-307X}
\href{https://doi.org/10.1016/j.tics.2016.07.002}{doi:\nolinkurl{10.1016/j.tics.2016.07.002}}


\bibitem[Shah and Bender(2022)]%
        {shah_situating_2022}
\bibfield{author}{\bibinfo{person}{Chirag Shah} {and} \bibinfo{person}{Emily~M. Bender}.} \bibinfo{year}{2022}\natexlab{}.
\newblock \showarticletitle{Situating {{Search}}}. In \bibinfo{booktitle}{\emph{Proceedings of the 2022 {{Conference}} on {{Human Information Interaction}} and {{Retrieval}}}} \emph{(\bibinfo{series}{{{CHIIR}} '22})}. \bibinfo{publisher}{Association for Computing Machinery}, \bibinfo{address}{New York, NY, USA}, \bibinfo{pages}{221--232}.
\newblock
\showISBNx{978-1-4503-9186-3}
\href{https://doi.org/10.1145/3498366.3505816}{doi:\nolinkurl{10.1145/3498366.3505816}}


\bibitem[Sharma et~al\mbox{.}(2024)]%
        {sharma_generative_2024}
\bibfield{author}{\bibinfo{person}{Nikhil Sharma}, \bibinfo{person}{Q.~Vera Liao}, {and} \bibinfo{person}{Ziang Xiao}.} \bibinfo{year}{2024}\natexlab{}.
\newblock \showarticletitle{Generative {{Echo Chamber}}? {{Effect}} of {{LLM-Powered Search Systems}} on {{Diverse Information Seeking}}}. In \bibinfo{booktitle}{\emph{Proceedings of the 2024 {{CHI Conference}} on {{Human Factors}} in {{Computing Systems}}}} \emph{(\bibinfo{series}{{{CHI}} '24})}. \bibinfo{publisher}{Association for Computing Machinery}, \bibinfo{address}{New York, NY, USA}, \bibinfo{pages}{1--17}.
\newblock
\showISBNx{979-8-4007-0330-0}
\href{https://doi.org/10.1145/3613904.3642459}{doi:\nolinkurl{10.1145/3613904.3642459}}


\bibitem[Smith and Rieh(2019)]%
        {smith_knowledgecontext_2019}
\bibfield{author}{\bibinfo{person}{Catherine~L. Smith} {and} \bibinfo{person}{Soo~Young Rieh}.} \bibinfo{year}{2019}\natexlab{}.
\newblock \showarticletitle{Knowledge-{{Context}} in {{Search Systems}}: {{Toward Information-Literate Actions}}}. In \bibinfo{booktitle}{\emph{Proceedings of the 2019 {{Conference}} on {{Human Information Interaction}} and {{Retrieval}}}} \emph{(\bibinfo{series}{{{CHIIR}} '19})}. \bibinfo{publisher}{Association for Computing Machinery}, \bibinfo{address}{New York, NY, USA}, \bibinfo{pages}{55--62}.
\newblock
\showISBNx{978-1-4503-6025-8}
\href{https://doi.org/10.1145/3295750.3298940}{doi:\nolinkurl{10.1145/3295750.3298940}}


\bibitem[Subramanian et~al\mbox{.}(2023)]%
        {subramanian_combining_2023}
\bibfield{author}{\bibinfo{person}{Harishankar~Vasudevanallur Subramanian}, \bibinfo{person}{Casey Canfield}, \bibinfo{person}{Daniel~B. Shank}, {and} \bibinfo{person}{Matthew Kinnison}.} \bibinfo{year}{2023}\natexlab{}.
\newblock \showarticletitle{Combining Uncertainty Information with {{AI}} Recommendations Supports Calibration with Domain Knowledge}.
\newblock \bibinfo{journal}{\emph{Journal of Risk Research}} \bibinfo{volume}{26}, \bibinfo{number}{10} (\bibinfo{date}{Oct.} \bibinfo{year}{2023}), \bibinfo{pages}{1137--1152}.
\newblock
\showISSN{1366-9877}
\href{https://doi.org/10.1080/13669877.2023.2259406}{doi:\nolinkurl{10.1080/13669877.2023.2259406}}


\bibitem[Sun and Wang(2026)]%
        {sun_be_2026}
\bibfield{author}{\bibinfo{person}{Yuan Sun} {and} \bibinfo{person}{Ting Wang}.} \bibinfo{year}{2026}\natexlab{}.
\newblock \showarticletitle{Be {{Friendly}}, {{Not Friends}}: {{How LLM Sycophancy Shapes User Trust}}}. In \bibinfo{booktitle}{\emph{Proceedings of the 2026 {{CHI Conference}} on {{Human Factors}} in {{Computing Systems}}}} \emph{(\bibinfo{series}{{{CHI}} '26})}. \bibinfo{publisher}{Association for Computing Machinery}, \bibinfo{address}{New York, NY, USA}, \bibinfo{pages}{1--15}.
\newblock
\showISBNx{979-8-4007-2278-3}
\href{https://doi.org/10.1145/3772318.3791079}{doi:\nolinkurl{10.1145/3772318.3791079}}


\bibitem[Tober(2022)]%
        {tober2022zero}
\bibfield{author}{\bibinfo{person}{Marcus Tober}.} \bibinfo{year}{2022}\natexlab{}.
\newblock \showarticletitle{Zero-clicks study}.
\newblock \bibinfo{howpublished}{https://www.semrush.com/blog/zero-clicks-study/}.
\newblock \bibinfo{journal}{\emph{Semrush Blog}} (\bibinfo{year}{2022}).
\newblock


\bibitem[Trielli and Diakopoulos(2019)]%
        {trielli_search_2019a}
\bibfield{author}{\bibinfo{person}{Daniel Trielli} {and} \bibinfo{person}{Nicholas Diakopoulos}.} \bibinfo{year}{2019}\natexlab{}.
\newblock \showarticletitle{Search as {{News Curator}}: {{The Role}} of {{Google}} in {{Shaping Attention}} to {{News Information}}}. In \bibinfo{booktitle}{\emph{Proceedings of the 2019 {{CHI Conference}} on {{Human Factors}} in {{Computing Systems}}}} \emph{(\bibinfo{series}{{{CHI}} '19})}. \bibinfo{publisher}{Association for Computing Machinery}, \bibinfo{address}{New York, NY, USA}, \bibinfo{pages}{1--15}.
\newblock
\showISBNx{978-1-4503-5970-2}
\href{https://doi.org/10.1145/3290605.3300683}{doi:\nolinkurl{10.1145/3290605.3300683}}


\bibitem[Trippas et~al\mbox{.}(2024)]%
        {trippas_what_2024}
\bibfield{author}{\bibinfo{person}{Johanne~R. Trippas}, \bibinfo{person}{Sara Fahad~Dawood Al~Lawati}, \bibinfo{person}{Joel Mackenzie}, {and} \bibinfo{person}{Luke Gallagher}.} \bibinfo{year}{2024}\natexlab{}.
\newblock \showarticletitle{What Do {{Users Really Ask Large Language Models}}? {{An Initial Log Analysis}} of {{Google Bard Interactions}} in the {{Wild}}}. In \bibinfo{booktitle}{\emph{Proceedings of the 47th {{International ACM SIGIR Conference}} on {{Research}} and {{Development}} in {{Information Retrieval}}}} \emph{(\bibinfo{series}{{{SIGIR}} '24})}. \bibinfo{publisher}{Association for Computing Machinery}, \bibinfo{address}{New York, NY, USA}, \bibinfo{pages}{2703--2707}.
\newblock
\showISBNx{979-8-4007-0431-4}
\href{https://doi.org/10.1145/3626772.3657914}{doi:\nolinkurl{10.1145/3626772.3657914}}


\bibitem[Trippas et~al\mbox{.}(2025)]%
        {trippas_adapting_2025a}
\bibfield{author}{\bibinfo{person}{Johanne~R. Trippas}, \bibinfo{person}{Damiano Spina}, {and} \bibinfo{person}{Falk Scholer}.} \bibinfo{year}{2025}\natexlab{}.
\newblock \showarticletitle{Adapting {{Generative Information Retrieval Systems}} to {{Users}}, {{Tasks}}, and {{Scenarios}}}.
\newblock In \bibinfo{booktitle}{\emph{Information {{Access}} in the {{Era}} of {{Generative AI}}}}, \bibfield{editor}{\bibinfo{person}{Ryen~W. White} {and} \bibinfo{person}{Chirag Shah}} (Eds.). \bibinfo{publisher}{Springer Nature Switzerland}, \bibinfo{address}{Cham}, \bibinfo{pages}{73--109}.
\newblock
\showISBNx{978-3-031-73147-1}
\href{https://doi.org/10.1007/978-3-031-73147-1_4}{doi:\nolinkurl{10.1007/978-3-031-73147-1_4}}


\bibitem[Ulloa and Kacperski(2024)]%
        {ulloa_search_2024}
\bibfield{author}{\bibinfo{person}{Roberto Ulloa} {and} \bibinfo{person}{Celina~Sylwia Kacperski}.} \bibinfo{year}{2024}\natexlab{}.
\newblock \showarticletitle{Search Engine Effects on News Consumption: {{Ranking}} and Representativeness Outweigh Familiarity in News Selection}.
\newblock \bibinfo{journal}{\emph{New Media \& Society}} \bibinfo{volume}{26}, \bibinfo{number}{11} (\bibinfo{date}{Nov.} \bibinfo{year}{2024}), \bibinfo{pages}{6552--6578}.
\newblock
\showISSN{1461-4448}
\href{https://doi.org/10.1177/14614448231154926}{doi:\nolinkurl{10.1177/14614448231154926}}


\bibitem[Uusikyl{\"a} et~al\mbox{.}(2024)]%
        {uusikyla_introduction_2024}
\bibfield{author}{\bibinfo{person}{Petri Uusikyl{\"a}}, \bibinfo{person}{Harri Jalonen}, \bibinfo{person}{Valdemar Kallunki}, \bibinfo{person}{Anssi Kein{\"a}nen}, {and} \bibinfo{person}{Silvia Sommarberg}.} \bibinfo{year}{2024}\natexlab{}.
\newblock \showarticletitle{Introduction to {{Information Resilience}} in the {{Context}} of {{National Preparedness}}}.
\newblock In \bibinfo{booktitle}{\emph{Information {{Resilience}} and {{Comprehensive Security}}: {{Challenges}} and {{Complexities}} in {{Wicked Environments}}}}, \bibfield{editor}{\bibinfo{person}{Petri Uusikyl{\"a}}, \bibinfo{person}{Harri Jalonen}, {and} \bibinfo{person}{Annukka Jokipii}} (Eds.). \bibinfo{publisher}{Springer Nature Switzerland}, \bibinfo{address}{Cham}, \bibinfo{pages}{1--18}.
\newblock
\showISBNx{978-3-031-66196-9}
\href{https://doi.org/10.1007/978-3-031-66196-9_1}{doi:\nolinkurl{10.1007/978-3-031-66196-9_1}}


\bibitem[{van der Bles} et~al\mbox{.}(2020)]%
        {vanderbles_effects_2020}
\bibfield{author}{\bibinfo{person}{Anne~Marthe {van der Bles}}, \bibinfo{person}{Sander {van der Linden}}, \bibinfo{person}{Alexandra L.~J. Freeman}, {and} \bibinfo{person}{David~J. Spiegelhalter}.} \bibinfo{year}{2020}\natexlab{}.
\newblock \showarticletitle{The Effects of Communicating Uncertainty on Public Trust in Facts and Numbers}.
\newblock \bibinfo{journal}{\emph{Proceedings of the National Academy of Sciences}} \bibinfo{volume}{117}, \bibinfo{number}{14} (\bibinfo{date}{April} \bibinfo{year}{2020}), \bibinfo{pages}{7672--7683}.
\newblock
\href{https://doi.org/10.1073/pnas.1913678117}{doi:\nolinkurl{10.1073/pnas.1913678117}}


\bibitem[{van der Sluis}(2025)]%
        {vandersluis_wanting_2025}
\bibfield{author}{\bibinfo{person}{Frans {van der Sluis}}.} \bibinfo{year}{2025}\natexlab{}.
\newblock \showarticletitle{Wanting Information: {{Uncertainty}} and Its Reduction through Search Engagement}.
\newblock \bibinfo{journal}{\emph{Information Processing \& Management}} \bibinfo{volume}{62}, \bibinfo{number}{2} (\bibinfo{date}{March} \bibinfo{year}{2025}), \bibinfo{pages}{103890}.
\newblock
\showISSN{0306-4573}
\href{https://doi.org/10.1016/j.ipm.2024.103890}{doi:\nolinkurl{10.1016/j.ipm.2024.103890}}


\bibitem[Wihbey(2024)]%
        {wihbey_ai_2024}
\bibfield{author}{\bibinfo{person}{John Wihbey}.} \bibinfo{year}{2024}\natexlab{}.
\newblock \bibinfo{title}{{{AI}} and {{Epistemic Risk}} for {{Democracy}}: {{A Coming Crisis}} of {{Public Knowledge}}?}
\newblock
\showeprint[social science research network]{4805026}
\href{https://doi.org/10.2139/ssrn.4805026}{doi:\nolinkurl{10.2139/ssrn.4805026}}


\bibitem[Wojcieszak et~al\mbox{.}(2022)]%
        {wojcieszak_avenues_2022}
\bibfield{author}{\bibinfo{person}{Magdalena Wojcieszak}, \bibinfo{person}{Ericka {Menchen-Trevino}}, \bibinfo{person}{Joao F.~F. Goncalves}, {and} \bibinfo{person}{Brian Weeks}.} \bibinfo{year}{2022}\natexlab{}.
\newblock \showarticletitle{Avenues to {{News}} and {{Diverse News Exposure Online}}: {{Comparing Direct Navigation}}, {{Social Media}}, {{News Aggregators}}, {{Search Queries}}, and {{Article Hyperlinks}}}.
\newblock \bibinfo{journal}{\emph{The International Journal of Press/Politics}} \bibinfo{volume}{27}, \bibinfo{number}{4} (\bibinfo{date}{Oct.} \bibinfo{year}{2022}), \bibinfo{pages}{860--886}.
\newblock
\showISSN{1940-1612}
\href{https://doi.org/10.1177/19401612211009160}{doi:\nolinkurl{10.1177/19401612211009160}}


\bibitem[Yang et~al\mbox{.}(2025)]%
        {yang_search+chat_2025}
\bibfield{author}{\bibinfo{person}{Yuyu Yang}, \bibinfo{person}{Kelsey Urgo}, \bibinfo{person}{Jaime Arguello}, {and} \bibinfo{person}{Robert Capra}.} \bibinfo{year}{2025}\natexlab{}.
\newblock \showarticletitle{Search+{{Chat}}: {{Integrating Search}} and {{GenAI}} to {{Support Users}} with {{Learning-oriented Search Tasks}}}. In \bibinfo{booktitle}{\emph{Proceedings of the 2025 {{ACM SIGIR Conference}} on {{Human Information Interaction}} and {{Retrieval}}}} \emph{(\bibinfo{series}{{{CHIIR}} '25})}. \bibinfo{publisher}{Association for Computing Machinery}, \bibinfo{address}{New York, NY, USA}, \bibinfo{pages}{57--70}.
\newblock
\showISBNx{979-8-4007-1290-6}
\href{https://doi.org/10.1145/3698204.3716446}{doi:\nolinkurl{10.1145/3698204.3716446}}


\end{thebibliography}

\appendix

\end{document}